\documentclass[11pt]{article}
\usepackage[margin=1in]{geometry}
\usepackage{amsmath,amssymb,amsthm}
\usepackage{graphicx}
\usepackage{booktabs}
\usepackage{microtype}
\usepackage[numbers,sort&compress]{natbib}
\usepackage[hidelinks]{hyperref}
\hypersetup{pdftitle={Pandora's Box with Disappearing Boxes: An Unconditional Half and Its Limits}, pdfauthor={Nanda Kishore B}}

\newtheorem{theorem}{Theorem}
\newtheorem{proposition}[theorem]{Proposition}
\newtheorem{lemma}[theorem]{Lemma}
\newtheorem{corollary}[theorem]{Corollary}
\newtheorem{conjecture}[theorem]{Conjecture}
\theoremstyle{definition}
\newtheorem{definition}[theorem]{Definition}
\newtheorem{remark}[theorem]{Remark}
\newtheorem{example}[theorem]{Example}

\newcommand{\E}{\mathbb{E}}
\newcommand{\Prob}{\Pr}
\newcommand{\OPT}{\mathrm{OPT}}
\newcommand{\ALG}{\mathrm{ALG}}
\newcommand{\pfix}{\pi_{\mathrm{fixed}}}

\title{Pandora's Box with Disappearing Boxes:\\ An Unconditional Half and Its Limits}
\author{Nanda Kishore B\\ Department of Physics and Department of Mathematics and Computing\\ Birla Institute of Technology and Science, Pilani, India\\ \texttt{nanda@halfbakedtakes.dev}}
\date{November 2026}

\begin{document}
\maketitle

\begin{abstract}
We study Pandora's box when rivals remove unopened boxes: after each round, every unopened box disappears independently with
probability $q$. When opened boxes can also disappear, this is the case of free acquisition and a common removal rate in the
model of Brown and Uru (2024), who obtain
$1 - 1/e$ of the optimum under a condition on box types. We show that a competition-aware threshold rule obtains at least half
of the optimum for every instance and removal rate, with no condition. The key step is a positive correlation between the
events that a box survives until its turn and that no earlier box was accepted. On instances with large groups of identical
boxes, every block-wise policy, which keeps each group in one block of a fixed list, can be held to half the optimum; this class
contains the policies of Brown and Uru. When opened boxes may also disappear, their Lagrangian bound can be close to twice the
optimum. If rivals only devalue opened boxes, the guarantee of Amanatidis et al.\ is unchanged.
\end{abstract}

\section{Introduction}
\label{sec:intro}

In Pandora's box problem \citep{Weitzman1979} a searcher faces $n$ boxes. Box $i$ hides a reward $V_i$ with a known
distribution and can be opened at cost $c_i$; the searcher opens boxes adaptively and keeps the best reward found. In many
markets the options are contested: a house is sold to another buyer, a candidate accepts another offer. Competition can then
act in two ways. It can lower the value of an option that has been inspected but not yet taken, or it can remove an option
before it is inspected. Removal differs from decay: under removal the set of available boxes shrinks during the search, and the
optimal strategy reacts to it. This paper studies both effects, with the main focus on removal.

In the \emph{removal model}, after each round in which the searcher continues, each unopened box disappears with probability
$q = 1 - x$, independently. The searcher sees which boxes remain. Rules designed for $q = 0$ can fail badly here. Weitzman's
index rule can be arbitrarily bad \citep[Example 1]{BrownUru2023SSRN}, and so can the strategy of \citet{AmanatidisEtAl2025}
(Appendix~\ref{app:unaware}). In variant U, where opened boxes that were not collected can also disappear, the removal model is
a special case of the model of sequential search with acquisition uncertainty of \citet{BrownUru2024}, with free acquisition and
one removal rate for all boxes. They prove a Lagrangian upper bound $V^{\lambda^*}$ and give a policy that gets $1 - 1/e$ of the
optimum. This needs a condition on the boxes, their condition (a), which asks two orders of the box types to agree. It holds for
identical boxes. Removing the condition is an open problem they pose, and \citet{Uru2026} poses it as well.

\paragraph{Our contributions.} We prove three results.
\begin{enumerate}
\item \emph{An unconditional half} (Section~\ref{sec:half}). For every instance and every $q \in [0,1]$, a single threshold
rule $\ALG(t^*)$, which lists the boxes by decreasing surplus above a threshold $t^*$ that accounts for removal and stops at
the first reward above $t^*$, obtains at least $t^* \ge \OPT/2$ (Theorem~\ref{thm:main}). No condition on the boxes is needed,
and the factor $2$ is tight for this rule at every $q$. The key step is a correlation inequality for lists under removal
(Lemma~\ref{lem:cov}).
\item \emph{The limits of the half} (Section~\ref{sec:limits}). A policy is \emph{block-wise} if it follows a fixed list in
which each group of identical boxes forms one block. Our rule and the priority policies of \citet{BrownUru2024} are block-wise.
For every $\varepsilon > 0$, some instance with two groups holds every block-wise policy to $(1/2 + \varepsilon)\OPT$
(Theorem~\ref{thm:static}). So to beat one half with a fixed list, a policy must split a group. This is a limit result. At a
fixed size, for example $10^{12}$ sure boxes, block-wise policies that accept or discard on the spot get at most $0.578$ of
$\OPT$ (Proposition~\ref{prop:split}, a computation). We also show that in variant U the Lagrangian bound of
\citet{BrownUru2024} can be far from the optimum: more than $e/(e-1)$ times $\OPT$ with ten boxes (Proposition~\ref{prop:gap},
a computation), and close to $2$ times $\OPT$ with many boxes (Proposition~\ref{prop:halfgap}). Whether any policy gets
$(1/2 + c)\OPT$ for a constant $c > 0$ is open.
\item \emph{Decay is harmless} (Section~\ref{sec:decay}). If rivals only lower the value of opened boxes, through any random
competitor process that the optimum may observe, the $0.7258$ guarantee of \citet{AmanatidisEtAl2025} for Pandora's box with
value discounting holds unchanged (Proposition~\ref{prop:decay}); neither of the two conditions we use can be dropped. This
result is a short extension of an existing proof.
\end{enumerate}

\paragraph{Technical overview.}
\emph{Result 1.} Removal ignores rewards, so we can extend the threshold surplus bound of \citet{QinEtAl2026} to random
availability: every strategy obtains at most $t$ plus the value of a greedy opener (Lemma~\ref{lem:upper}). The lower bound
follows \citet{SamuelCahn1984} and needs one new fact, a positive correlation between the events that a box survives until its
turn and that no earlier box was accepted (Lemma~\ref{lem:cov}). The same lemma gives the conclusion of a step in the analysis of
\citet{BrownUru2024} (Remark~\ref{rem:step2}).

\emph{Result 2.} For the number $C$ of boxes a list opens while passing $n$ boxes, $\E[x^{-C}] = 1 + n(1-x)/x$ exactly
(Lemma~\ref{lem:countingid}). So a large group of identical boxes behaves like a box with a deadline. With many long shots and
fewer sure boxes, a block-wise policy obtains about $1$, while opening a few long shots and then the sure boxes obtains about
$2$.

\begin{sloppypar}
\paragraph{Organization.} Section~\ref{sec:related} discusses related work, and Section~\ref{sec:model} defines the model.
Sections~\ref{sec:half}, \ref{sec:limits} and~\ref{sec:decay} contain Results 1, 2 and 3. Section~\ref{sec:experiments} reports
computations, and Section~\ref{sec:open} discusses open problems and limitations. The
proofs of the main results are in Appendix~\ref{app:proofs}. Appendix~\ref{app:beyond} contains supplementary results, on which
the main results do not depend, and Appendix~\ref{app:instances} contains instances and numerical details.
\end{sloppypar}

\section{Related work}
\label{sec:related}

\paragraph{Disappearing alternatives.} The closest work is \citet{BrownUru2024}. In their model, alternatives, explored or not,
remain available after each exploration with a survival probability, and acquiring an alternative may also fail. With free
acquisition and a common survival probability $x$ their model is our removal model with variant U. They show that a threshold
policy from an infinite alternative relaxation is asymptotically optimal with many alternatives, and that a Lagrangian
priority policy, which goes through the box types in a fixed order with a single threshold, obtains at least $1 - (1 - 1/N_D)^{N_D} \ge 1 - 1/e$ of the
optimum, where $N_D$ is the number of dominant types. This requires that there is no removal, or that two orderings of the
types derived from the Lagrangian dual coincide and are strict (their condition (a)). They note that general conditions remain
an open challenge, and the dissertation \citet{Uru2026} keeps this result unchanged. They also show that Weitzman's rule can
be arbitrarily bad. When we cite a theorem, proposition, example or proof step of Brown and Uru by number, the number refers
to their SSRN version \citep{BrownUru2023SSRN}. Our Theorem~\ref{thm:main} has a weaker constant but needs no condition, and its
proof uses a threshold surplus bound and a correlation inequality instead of Lagrangian duality. In this model their bound is the minimum over $t$ of
our upper bounds (Remark~\ref{rem:dual}).

\paragraph{Pandora's box over time.} \citet{AmanatidisEtAl2025}, whose conference version is \citep{AmanatidisEtAl2024}, study
Pandora's box with time-dependent costs and distributions, processing times and decay of inspected rewards, and give a
$1/0.7258$ approximation\footnote{The journal version states $1.37$; the proof gives the factor $1/0.7258 = 1.3778\ldots$.} for
value discounting using the free order prophet inequality of \citet{BubnaChiplunkar2023}. Our
Proposition~\ref{prop:decay} checks that their proof carries over to competitor-driven decay. \citet{BergerEtAl2024} study
known deadlines for opening and selection, and \citet{QinEtAl2026} obtain a $1/2$ approximation for known deadlines with a
direct threshold surplus argument; we extend their upper bound to random availability. \citet{QinEtAl2026} also prove two
limits for known deadlines: no policy that decides on the spot, even a fully adaptive one, obtains more than half of the best
fixed-order policy that may defer its choice until it stops (their Theorem 2), and a policy that fixes its opening order in
advance cannot guarantee more than about $0.778$ of the fully adaptive optimum (their Theorem 3). Our Theorem~\ref{thm:static}
is of a different kind: it limits a class of fixed-list policies against the optimum of the same model, and its instances work
because large groups of identical boxes behave like boxes with deadlines. Proposition~\ref{prop:halfgap} limits a benchmark,
not a policy class.

\paragraph{Threshold rules.} \citet{SamuelCahn1984} shows that the threshold $b$ solving $b = \sum_i \E[(X_i - b)^+]$ obtains half
of the expected maximum of independent random variables, and that no fixed threshold does better in general. At $q = 0$ our
threshold is her threshold applied to the capped rewards $\min(V_i, r_i)$, the reduction of Pandora's box to a prophet problem
used by \citet{KleinbergWaggonerWeyl2016}. \citet{Weitzman1979} proves the optimality of the index rule without removal.

\paragraph{Commitment and optional inspection.} In Pandora's box with commitment the searcher must accept or discard each box
right after opening it. \citet{FuLiXu2018} give a PTAS for this problem, and \citet{SegevSingla2021} give an EPTAS. Our policies
that accept or discard on the spot follow the same rule. Several of our results concern such policies, and in variant R a policy
that keeps a reward can do much better (Section~\ref{sec:limits}). In another variant the searcher may take a box without opening
it \citep{Doval2018,BeyhaghiKleinberg2019}. In our model a box must be opened before it is collected.

\paragraph{Other work.} Random availability appears in prophet problems with perishable items and monotone hazard rates
\citep{AlijaniEtAl2020}, random horizons \citep{GiambartolomeiEtAl2024}, options expiring at random times with known values
\citep{XuGhugePerezSalazar2024}, acceptance that fails after a delay \citep{MartinezEtAl2026}, removal of the top values
\citep{CorreaEtAl2025} and recall at a decayed value \citep{BenomarEtAl2024}; none of these works involves costly inspection.
Competition
among agents selecting from one stream is studied in \citep{EzraFeldmanKupfer2021,GensbittelPizarroRenault2021} and with deferred
selection in \citep{EzraFeldmanKupfer2020}; two searchers looking for one prize in \citep{FershtmanRubinstein1997}; congestion
over a safe option in \citep{Thomas2011}; markets in which a descending price coordinates costly information acquisition in
\citep{KleinbergWaggonerWeyl2016,BowersWaggoner2022}; and competition among the boxes themselves in \citep{DingEtAl2023}.
Surveys and variants of Pandora's box are in \citep{BeyhaghiCai2023}, and correlated rewards in \citep{ChawlaEtAl2020}.

\section{Model}
\label{sec:model}

\begin{table}[t]
\centering
\small
\begin{tabular}{@{}lp{0.76\textwidth}@{}}
\toprule
Symbol & Meaning \\
\midrule
$V_i$, $c_i$ & reward of box $i$ (finite support, independent across boxes) and its opening cost \\
$r_i$ & reservation value, the solution of $\E[(V_i - r_i)^+] = c_i$ \\
$Y_i$, $Y_i^+$ & capped reward $\min(V_i, r_i)$ and its positive part \\
$p_i(t)$, $w_i(t)$ & $\Prob[Y_i > t]$ and the surplus $\E[(Y_i - t)^+]$ at threshold $t \ge 0$ \\
$q$, $x$, $\beta$ & removal probability per round, survival probability $x = 1 - q$, and $\beta = (1 - x)/x$ \\
$C_k$, $d_k$ & boxes opened before the $k$-th list box in the no-stop run, and $d_k = \E[x^{C_k}]$ \\
$\tau_s$ & number of boxes opened by the no-stop run of a list of $s$ boxes; $\E[\tau_s] = d_1 + \dots + d_s$ \\
$W^*(t)$ & value of the greedy opener for the weights $w_i(t)$ \\
$t^*$, $\ALG(t)$ & the solution of $t = W^*(t)$, and the threshold rule with threshold $t$ \\
$V^{\lambda^*}$ & Lagrangian bound of \citet{BrownUru2024}, equal to $\min_t (t + W^*(t))$ \\
$h_i$, $p_i$, $\Delta_i$ & two-point box: reward $h_i$ with probability $p_i$, else $0$; $\Delta_i = p_i h_i - c_i$ (Appendix~\ref{app:beyond}) \\
$\nu_i$, $\alpha_i$ & penalty $w_i(v^*)$ of a dominant box and its acceptance probability in the policies of \citet{BrownUru2024} \\
$u(\pi)$ & utility of strategy $\pi$: the collected reward minus the total opening cost \\
\bottomrule
\end{tabular}
\caption{Notation.}
\label{tab:notation}
\end{table}

\paragraph{Boxes.} There are $n$ boxes. Box $i$ has cost $c_i \ge 0$ and reward $V_i \ge 0$ with a known distribution of finite
support, independent across boxes. The reservation value $r_i$ solves $\E[(V_i - r_i)^+] = c_i$; if $c_i = 0$, $r_i$ is the
largest support point. Table~\ref{tab:notation} collects the notation. For a two-point box with $c_i \le p_i h_i$,
$r_i = h_i - c_i/p_i$ (if $c_i > p_i h_i$, then $r_i = p_i h_i - c_i < 0$ and the box is never worth opening),
$p_i(t) = p_i$ for $t < r_i$ and $p_i(t) = 0$ otherwise, and $w_i(t) = p_i(r_i - t)^+$; so for two-point boxes $p_i$ denotes
the success probability.

\paragraph{The removal model.} Processing times are zero and costs and distributions are fixed. At the start of round $m$ the
searcher sees the set $S_m$ of unopened boxes that are still present, where $S_1$ contains all boxes. It halts, or opens one
box of $S_m$ and may halt immediately afterwards. If it continues, every box of $S_m$ other than the one just opened is removed
with probability $q$, independently. When $S_m$ is empty the searcher must halt. Equivalently, every box $j$ has an independent
lifetime $\Lambda_j$ with $\Prob[\Lambda_j \ge m] = x^{m-1}$ and is present in round $m$ if and only if $\Lambda_j \ge m$. If each
of $k$ rivals takes a given box with probability $\zeta$ per round, independently, then $q = 1 - (1 - \zeta)^k$. In \emph{variant R} opened boxes
stay available and the searcher collects the largest reward among them. In \emph{variant U} an opened box that has not been
collected is also removed with probability $q$ after each round in which the searcher continues; this is the costless
acquisition case of the model of \citet{BrownUru2024} with a common survival probability. A strategy \emph{accepts} a box if it
halts in the round in which it opens the box and collects it. A policy \emph{accepts or discards on the spot} if every reward
it collects is collected in the round in which it is opened. The utility $u(\pi)$ of a strategy $\pi$ is the collected reward
minus the total opening cost, and in each variant $\OPT$ is the largest expected utility over all adaptive strategies.

\paragraph{Lists and the no-stop run.} A \emph{list} is an order of a set of boxes. Its \emph{no-stop run} opens, in every
round, the first present unopened box of the list and never halts. Let $O_k$ be the set of list boxes before the $k$-th one
that the no-stop run opens and $C_k = |O_k|$. The $k$-th box is opened exactly when it survives $C_k$ removal steps, which has
conditional probability $x^{C_k}$ given the past. The law of $C_k$, and hence $d_k = \E[x^{C_k}]$, does not depend on the list.
For a box $i$ at position $k$ of a list we also write $O_i = O_k$ and $C_i = C_k$; $\tau_s = C_{s+1}$ is the number of boxes
opened while the run passes the first $s$ boxes.

\section{An unconditional half}
\label{sec:half}

\subsection{The upper bound}

An \emph{opener} is a rule that opens at most one present box per round and may stop; its value for weights $w$ is the expected
total weight of the boxes it opens. An opener may use extra randomness only if it is independent of the whole removal process.
The \emph{greedy opener} opens, in every round, the present unopened box of largest weight. For $t \ge 0$ let $W^*(t)$ be the
value of the greedy opener for the weights $w_i(t)$.

\begin{lemma}\label{lem:upper}
Fix $t \ge 0$. The greedy opener is optimal among all openers, and every strategy $\pi$ satisfies $\E[u(\pi)] \le t + W^*(t)$.
\end{lemma}

\emph{Proof sketch.} A strategy keeps at most one reward. Since the decision to open $i$ is independent of $V_i$, costs can be
charged through the reservation values: in expectation, the utility is at most $\E[\max_{i \text{ opened}} Y_i^+] \le t +
\sum_i \Prob[\pi \text{ opens } i]\, w_i(t)$, using $y \le t + (y - t)^+$. The right side is $t$ plus the value of an opener for
the weights $w_i(t)$. Optimality of the greedy opener follows from a
swap: replacing a box by a heavier one changes the value of any opener by at most the difference of the weights, and
exchangeability makes the swapped run a relabeling of the original one. The full proof is in Appendix~\ref{app:upper}.
$\square$

\begin{remark}[Other removal rules]\label{rem:upper-general}
The proof of Lemma~\ref{lem:upper} uses only four facts about removal. It ignores the rewards, it acts only on unopened boxes, it
is the same in every round, and it is
exchangeable, that is, its law does not change when the boxes are relabeled. So
both statements of the lemma hold for every removal rule with these properties, for example when exactly $k$ uniformly random
boxes are removed per round. The precise conditions are stated in Appendix~\ref{app:upper}.
\end{remark}

\begin{remark}[The bound of Brown and Uru]\label{rem:dual}
In the no-stop run the greedy opener opens the $k$-th box of its list exactly when it survives to its turn, so
$W^*(t) = \sum_k w_{(k)}(t)\, d_k$ with the weights sorted in decreasing order. For free acquisition and a common survival
probability, \citet[Propositions 5 and 6]{BrownUru2023SSRN} reduce their Lagrangian dual to minimizing $v + f(v)$, where
$f(v) = \sum_k \hat R_{(k)}(v)\, d_k$ and $\hat R_i(v) = \E[(V_i - v)^+] - c_i$ over the boxes with $r_i \ge v$, sorted in
decreasing order. Since $\E[(Y_i - t)^+] = \E[(V_i - t)^+] - c_i$ for $t \le r_i$ and $0$ otherwise, $f = W^*$, and their bound
is $V^{\lambda^*} = \min_t (t + W^*(t)) \le t^* + W^*(t^*)$. In this model Lemma~\ref{lem:upper} gives their bound by a different
route, in variant R as well as in variant U. Let $v^*$ be a minimizer of $t + W^*(t)$; a box is \emph{dominant} if $r_i \ge v^*$.
Their \emph{penalty order} $\sigma_p$ sorts the dominant boxes by decreasing $\nu_i = w_i(v^*)$, so it is our greedy order at $v^*$,
and their \emph{value order} $\sigma_v$ sorts them by decreasing $a_i = \nu_i/\alpha_i$, the expected net reward above $v^*$ per accepted box,
where $\alpha_i$ is the probability that their policy accepts box $i$ when it opens it (Appendix~\ref{app:prefix}). Their \emph{condition (a)} requires the two orders to coincide and to be strict. Both orders are
defined up to ties, and ties matter (Section~\ref{sec:experiments} and Appendix~\ref{app:free}).
\end{remark}

\subsection{The threshold rule and the correlation inequality}

For $t \ge 0$ call box $i$ \emph{eligible} if $p_i(t) > 0$, and list the eligible boxes by decreasing $w_i(t)$. The rule
$\ALG(t)$ opens, in every round, the first present unopened box of this list, and halts right after opening a box with
$V_i > t$. Let $t^*$ be the unique solution of $t = W^*(t)$.

\begin{remark}[Relation to Samuel-Cahn]
At $q = 0$, $W^*(t) = \sum_i \E[(Y_i - t)^+]$, so $t^*$ is the threshold $b^*$ of \citet{SamuelCahn1984}, the solution of
$b = \sum_i \E[(X_i - b)^+]$, applied to the capped rewards $Y_i^+$. In that case Theorem~\ref{thm:main} below is her prophet
inequality, carried to Pandora's box by the capping argument of \citet{KleinbergWaggonerWeyl2016}, and our proof of
$\E[u(\ALG(t^*))] \ge t^*$ follows her argument. The new part is random removal.
\end{remark}

\begin{theorem}\label{thm:conditional}
Suppose that for every eligible box $i$
\begin{equation}\label{eq:cov}
\E\Big[x^{C_i}\prod_{j \in O_i}(1 - p_j(t^*))\Big] \;\ge\; \E\big[x^{C_i}\big]\;\E\Big[\prod_{j \in O_i}(1 - p_j(t^*))\Big],
\end{equation}
where $O_i$ and $C_i$ refer to the no-stop run of the list of $\ALG(t^*)$. Then, in variant R, $\E[u(\ALG(t^*))] \ge t^* \ge
\OPT/2$. The same holds in variant U.
\end{theorem}

\emph{Proof sketch.} Let $P$ be the probability that $\ALG(t^*)$ accepts a box, that is, halts after opening a box with
$V_i > t^*$. Then $\E[u(\ALG)] \ge t^* P + \sum_i \Prob[\ALG \text{ opens } i]\, w_i(t^*)$. Box $i$, at position $k$ of the list, is
opened when it survives to its turn, with conditional probability $x^{C_k}$, and no earlier opened box was accepted, with
conditional probability $\prod_{j \in O_k}(1 - p_j)$. By \eqref{eq:cov}, $\Prob[\ALG \text{ opens } i] \ge d_k (1 - P)$, and
$\sum_k d_k w_{(k)}(t^*) = W^*(t^*) = t^*$. Hence
$\E[u(\ALG)] \ge t^* P + (1 - P) t^* = t^*$, and $\OPT \le 2t^*$ by Lemma~\ref{lem:upper}. Details are in
Appendix~\ref{app:upper}. $\square$

The factor $x^{C_i}$ is the probability that box $i$ is still present when its turn comes, and the product is the probability
that no box opened before it was accepted. Inequality~\eqref{eq:cov} states that these two events are positively correlated.

\begin{corollary}\label{cor:identical}
If all eligible boxes have the same $p_i(t^*)$, then \eqref{eq:cov} holds, so $\E[u(\ALG(t^*))] \ge \OPT/2$ for every $q \in [0,1]$.
At $q = 0$, \eqref{eq:cov} holds with equality for every instance.
\end{corollary}

Indeed, with equal $p_j$ both factors in \eqref{eq:cov} are nonincreasing functions of the integer $C_i$, and Chebyshev's
association inequality applies. For general boxes the two factors are not functions of $C_i$ alone, and the inclusion events
of the no-stop run are negatively dependent. The inequality nevertheless holds for every list.

\begin{lemma}\label{lem:cov}
Let $C_1 = 0$, $\Pi_1 = 1$, and for $k \ge 1$ let $J_k \in \{0,1\}$ with $\Prob[J_k = 1 \mid \text{past}] = x^{C_k}$,
$C_{k+1} = C_k + J_k$ and $\Pi_{k+1} = \Pi_k s_k^{J_k}$ with $s_k \in [0,1]$. Then $\E[\Pi_k \mid C_k = c]$ is nonincreasing in
$c$, and consequently $\E[x^{C_k}\Pi_k] \ge \E[x^{C_k}]\,\E[\Pi_k]$ for every $k$.
\end{lemma}

In the no-stop run, the $k$-th box of the list is opened exactly when it survives until its turn, so
$\Prob[J_k = 1 \mid \text{past}] = x^{C_k}$, and with $s_j = 1 - p_j(t^*)$ the lemma is \eqref{eq:cov}.

\emph{Idea.} A small count $C_k$ means that few boxes were opened so far. Then two things are likely: box $k$ is still present,
and no earlier box was accepted. We show that the probability of the second event, given $C_k = c$, falls as $c$ grows. The key
fact is that, after a reweighting, the law of $C_k$ is log-concave. So a larger count makes it more likely that the last step was
an opening. Chebyshev's association inequality then gives the claim. The full proof is in Appendix~\ref{app:cov}.

\begin{remark}[A step in the analysis of Brown and Uru]\label{rem:step2}
Since $\Pi_k$ is determined by the past, $\E[J_k \Pi_k] = \E[x^{C_k}\Pi_k] \ge d_k \E[\Pi_k]$ by Lemma~\ref{lem:cov}, so
$\E[\Pi_{k+1}] = \E[\Pi_k] - (1 - s_k)\E[J_k\Pi_k] \le (1 - (1 - s_k) d_k)\,\E[\Pi_k]$ and
\[
\E[\Pi_{k+1}] \;\le\; \prod_{j \le k} \big(1 - (1 - s_j)\, d_j\big) \qquad \text{for all } s_1, \dots, s_k \in [0,1].
\]
With $s_j = 1 - \rho_j/d_j$, where $\rho_j \le d_j$ is the acceptance probability that their argument assigns to position $j$
(denoted $\rho_k$ in Proposition~\ref{prop:prefix}), this is the inequality used in Step 2 of the proof of Theorem 2 of
\citet{BrownUru2023SSRN} (Theorem 9 of \citet{Uru2026}), assuming $x > 0$. In \citet{BrownUru2023SSRN} and in \citet{Uru2026},
Step 2 rests on a conditioning claim about later indicators given an earlier one, which is stated without a separate proof.
Lemma~\ref{lem:cov} does not prove that claim, but it gives the conclusion of Step 2 directly.
\end{remark}

\subsection{The main theorem}

\begin{theorem}\label{thm:main}
In the removal model, in variants R and U, for every instance and every $q \in [0,1]$, $\E[u(\ALG(t^*))] \ge t^* \ge \OPT/2$.
The factor $2$ is tight for $\ALG(t^*)$ at every $q$.
\end{theorem}

\begin{proof}
The inequality follows from Theorem~\ref{thm:conditional} and Lemma~\ref{lem:cov} with $s_j = 1 - p_j(t^*)$. Tightness: at
$q = 0$, a sure reward of $1$ next to a reward $2 + 1/\varepsilon$ with probability $\varepsilon$, with zero costs, gives the
ratio $(2 + \varepsilon)/(1 + 2\varepsilon)$, a form of the classical example recalled in \citet{SamuelCahn1984};
for $0 < q < 1$ the sure box is replaced by $N$ copies, and the ratio tends to $2$ as $N \to \infty$ and $\varepsilon \to 0$; at $q = 1$ a box worth $1 + 1/p$ with probability $p$ next to a sure
box worth $2 - \delta$ gives a ratio tending to $2$ (Appendix~\ref{app:cov}).
\end{proof}

\begin{remark}[Computing the rule]
The threshold $t^*$ can be found by bisection, since $t - W^*(t)$ is continuous and increasing. The numbers $d_k$ follow from a
recursion over the law of $C_k$.
\end{remark}

\begin{remark}[Comparison]
Where condition (a) of \citet{BrownUru2024} holds, their guarantee of $1 - 1/e$ is stronger. Our point is that no condition on
the boxes is needed. For identical boxes \citet{BrownUru2024} obtain $1 - 1/e$ with a threshold that accepts a reward equal to it
only with some probability. For $\ALG(t^*)$ the factor $2$ is tight even for identical boxes. Take the example of
\citet[Theorem 2]{SamuelCahn1984}: many identical boxes worth $0$, $a$ or $1$, and $q = 0$. Then $t^*$ lies just below $a$, and by
her Theorem 2 the ratio tends to $2$. On one computed instance of this kind, $\ALG(t^*)$ obtains $0.503$ of the optimum.
\end{remark}

\section{The limits of the half}
\label{sec:limits}

\subsection{Virtual time}

In the no-stop run of a list let $T_k = x^{-C_k}$, which we call the \emph{virtual time} at the $k$-th list box, and recall
$\beta = (1 - x)/x$.

\begin{lemma}[Counting identity]\label{lem:countingid}
In the no-stop run of any list, $\E[T_{k+1} \mid \text{past}] = T_k + \beta$, so $\E[x^{-C_{n+1}}] = 1 + n\beta$, and
$\E[C_{n+1}] \le L(n) := \log_{1/x}(1 + n\beta)$. Moreover $d_k$ is nonincreasing in $k$ and $d_{n+1} \le L(n)/n$.
\end{lemma}

Given the past, the $k$-th box is present at its turn with probability exactly $1/T_k$; if it is present, $T$ is multiplied by
$1/x$. So passing a box advances virtual time by $\beta$ on average, whether the box is present or not, and a box reached at
virtual time $T$ is present with probability $1/T$. A group of $n$ identical boxes is therefore opened at most $L(n)$ times in
expectation, and every box listed after it is present at its turn with probability at most $L(n)/n$: large groups behave like
boxes with deadlines. The bound on $\E[C_{n+1}]$ follows from the identity by Jensen's inequality, and the last claim from
$\sum_{k \le n} d_k = \E[C_{n+1}]$; the proofs are in Appendix~\ref{app:static} (Lemma~\ref{lem:counting}).

\subsection{Block-wise policies}

\begin{definition}
A policy is \emph{block-wise} if there is a fixed list in which each group of identical boxes appears in full,
as one consecutive block, or not at all, such that in every round the policy either stops or opens the first present unopened
box of the list. The stopping rule is arbitrary, possibly randomized and depending on the history. When it stops it collects what the model allows; in variant R this includes keeping the largest reward opened so far.
\end{definition}

The Lagrangian priority policies of \citet{BrownUru2024}, including their enhancement that takes the best remaining explored
reward at the end, are block-wise, and so is $\ALG(t)$ for every $t$ when ties are broken by box parameters.

\begin{example}[The instance]\label{ex:instance}
For $n \ge 2$ and $s \in (0, 1)$, group A consists of $n$ boxes worth $R = 1/s$ with probability $p = s/L(n)$ and $0$ otherwise,
so that $R\,p\,L(n) = 1$, and group B consists of $N_B = \lceil n/L(n)^2 \rceil$ boxes worth $1$; all costs are zero. Group A alone
is worth at most $R\,p\,\E[\#\text{A opened}] \le 1$ by Lemma~\ref{lem:countingid}. Group B alone is worth $1$. The list
``$M = \lceil N_B/L(n)^2 \rceil$ boxes of A, then B'' opens almost $L(n)$ boxes of A, because $L(M)/L(n) \to 1$, and then reaches
group B while virtual time is about $1 + M\beta \ll N_B$, so with probability close to $1$ at least one box of B is present at its
turn.
\end{example}

\begin{theorem}[Block-wise policies are held to one half]\label{thm:static}
Fix $x \in (0, 1)$. In variants R and U, for every $\varepsilon > 0$ there is an instance with two groups of identical two-point
boxes on which every block-wise policy, and $\ALG(t)$ for every $t$ with ties broken by box parameters,
obtains at most $(1/2 + \varepsilon)\,\OPT$. Together with Theorem~\ref{thm:main}, the factor $2$ is the best possible guarantee for
these policies, and $\ALG(t^*)$ attains it.
\end{theorem}

\emph{Proof sketch.} Take the instance of Example~\ref{ex:instance}. A policy in the class opens a subset of the boxes that the
no-stop run of its list opens and collects at most the largest reward among them, so it suffices to bound that quantity for the
four block orders. With A before B, every B box is reached after $C_{n+1}$ openings, so it is present with probability at most
$d_{n+1} \le L(n)/n$, and B contributes at most $N_B L(n)/n = o(1)$. With B before A, let $C'$ be the clock when the run reaches
group A. Lemma~\ref{lem:countingid} applied from clock $C'$ and Jensen's inequality bound the expected number of A boxes opened by
$\log_{1/x}(1 + n\beta x^{C'})$; by concavity of the logarithm and $\E[x^{C'}] = d_{N_B + 1} \le L(n)^3/n$, this is at most
$\log_{1/x}(1 + \beta L(n)^3) = o(L(n))$, so A contributes $o(1)$. Every block-wise policy therefore obtains at most $1 + o(1)$, while the
split list of Example~\ref{ex:instance} obtains at least $2 - 3s/2 - o(1)$, using a binomial lower bound on the number of A boxes it
opens. Letting $s \to 0$ and $n \to \infty$ proves the claim. The theorem also holds with positive costs: a cost $c$ per box changes
each value by at most $c$ times the expected number of opened boxes, which is $o(1)$ for $c = L(n)^{-2}$. The full proof is in
Appendix~\ref{app:static}. $\square$

Theorem~\ref{thm:static} is a statement about a limit: the ratio tends to $1/2$ only as the groups grow. The computed ratios
decrease slowly with the group sizes, and at every size we computed the class does better than $1/2$
(Appendix~\ref{app:instances}). The
Lagrangian priority policies of \citet{BrownUru2024} are block-wise, so without a condition their policy class
cannot reach $1 - 1/e$ even with the best sequence and threshold chosen in hindsight; the obstruction is against the optimum,
not only against their bound. If the copies are perturbed slightly, a single threshold can put some long shots before the sure
group and the rest after it; for such rules the obstruction concerns ties.

\begin{proposition}[A finite instance]\label{prop:split}
There is an instance with two groups of identical two-point boxes and zero costs (survival $x = 0.8$; $10^{12}$ boxes worth
$1$ surely and $5 \times 10^{14}$ long shots) on which, by computation, every block-wise policy that accepts or discards
each reward on the spot obtains at most $0.578$ of the optimum, to three decimals. With $x = 0.5$, $10^6$ sure boxes and
$2 \times 10^8$ long shots the bound is $0.620 < 1 - 1/e$.
\end{proposition}

\begin{table}[t]
\centering
\small
\begin{tabular}{lc}
\toprule
List & Value as $n \to \infty$ \\
\midrule
B, then A (blocks) & at most $1 + o(1)$ \\
A, then B (blocks) & at most $1 + o(1)$ \\
$M$ boxes of A, then B & at least $2 - 3s/2 - o(1)$ \\
\bottomrule
\end{tabular}
\qquad
\begin{tabular}{lc}
\toprule
Sure boxes ($x = 0.8$) & Ratio \\
\midrule
$10^6$ & $0.640$ \\
$10^8$ & $0.610$ \\
$10^{12}$ & $0.578$ \\
\bottomrule
\end{tabular}
\caption{The mechanism behind Theorem~\ref{thm:static}. Left: values of three list shapes for the instance of
Example~\ref{ex:instance}, from the proof. Right: computed ratio of the best block-wise policy that accepts or discards on the
spot to the value of the best split list, with the size of the first block optimized (parameters in Appendix~\ref{app:instances}).}
\label{tab:mechanism}
\end{table}

The lower bound on the optimum in Proposition~\ref{prop:split} is a split list: a block of long shots, about as many as there
are sure boxes, then the sure group, then the remaining long shots. The parameters are listed in Appendix~\ref{app:instances}.
The values are computed in double precision: the number of boxes opened so far evolves by a linear map for each box, and a group
of $m$ identical boxes is its $m$-th power, computed by repeated squaring. An independently written closed form in $90$-digit
arithmetic agrees to about $10^{-4}$, and a separate simulation agrees within one or two standard errors. With the first block
optimized, the ratio keeps falling with the group sizes (Table~\ref{tab:mechanism}), and by Theorem~\ref{thm:static} its infimum
is $1/2$. Small positive costs change every value by at most the cost times the expected number of opened boxes.

The proposition holds in both variants. It does not extend to all block-wise policies in variant R. There a block-wise policy
can open the sure group without accepting, then try the long shots, and keep the best reward.
On the two instances this gets between $0.588$ and $0.596$ of the optimum, and between $0.654$ and $0.682$. The ranges
come from computed lower and upper bounds on the optimum. In variant U the held reward can vanish, and this policy gets at most
$0.213$ and $0.291$. To get more than $1/2$ in general, a policy has to treat some identical boxes differently. It can split a group in a
fixed list, or use priorities that depend on the time or on the boxes still present.

\subsection{The benchmark of Brown and Uru}

The next two results concern the Lagrangian bound $V^{\lambda^*}$ of Remark~\ref{rem:dual}. They show that this benchmark can be
far from the optimum; they say nothing about the best guarantee against $\OPT$ itself.

\begin{proposition}[The bound can be loose; computation]\label{prop:gap}
There is an instance of the model of \citet{BrownUru2024} with ten boxes and $x = 0.8$ in which, in variant U,
$\OPT < 0.6318\, V^{\lambda^*} < (1 - 1/e)\, V^{\lambda^*}$.
\end{proposition}

The instance (Appendix~\ref{app:instances}) has two-point rewards and costs $10^{-4}$; the acceptance probabilities decay
geometrically along $\sigma_p$ and the penalties have a long flat tail. We computed $\OPT$ by exact dynamic programming and
confirmed it with a separately written dynamic program; the two agree to ten digits, and the value is $0.63172\, V^{\lambda^*}$
(Appendix~\ref{app:instances}). The constant $0.6318$ in the proposition is this ratio rounded up.
So without a condition no policy $\pi$ satisfies $\E[u(\pi)] \ge (1 - 1/e)V^{\lambda^*}$, and any guarantee of $1 - 1/e$ proved
against their bound needs a condition. In variant R the same instance has $\OPT = 0.80\, V^{\lambda^*}$. Proposition~\ref{prop:gap}
shows the gap with ten boxes and positive costs; Proposition~\ref{prop:halfgap} below shows that the ratio tends to $1/2$, but its
instances need many boxes.

\begin{proposition}[The factor two is best possible against the benchmark]\label{prop:halfgap}
Fix $x \in (0,1)$ and $N \ge 1$, and put $E_N = \E[\tau_N] = d_1 + \dots + d_N$. Take one box worth $1$ for sure and $N$ boxes
worth $E_N$ with probability $1/E_N^2$ (otherwise $0$), all with cost $0$. Then $V^{\lambda^*} \ge 2 - 2/E_N$, and in variant U
$\OPT \le 1 + 1/((1 - x) E_N)$. Since $E_N \to \infty$ as $N \to \infty$, $\OPT / V^{\lambda^*} \to 1/2$ in variant U, and so
also for the best policy that accepts or discards each reward on the spot.
\end{proposition}

\emph{Proof sketch.} For the bound, every fixed list gives a lower bound on $W^*(t)$: the long shots alone for $t \ge 1$, and the
sure box followed by the long shots for $t < 1$; minimizing over $t$ gives $2 - 2/E_N$. For the optimum, a successful long shot
is worth the largest possible reward, so the state is the number of present long shots and the state of the sure box
(unopened, held, or gone). The expected number of long shots opened is at most $E_N$, so the long shots alone are worth at most
$1$ in expectation, and an induction over the number of long shots shows that holding the sure box adds at most
$1/((1 - x)E_N)$, because the held box disappears at rate $1 - x$ while the long shots are opened. Finally
$d_k \ge 1/(1 + \beta(k-1))$ by Lemma~\ref{lem:countingid} and Jensen's inequality, so $E_N \ge \ln(1 + \beta N)/\beta$. The full
proof is in Appendix~\ref{app:halfgap}. $\square$

\begin{remark}
With Theorem~\ref{thm:main}, which gives $\OPT \ge \ALG(t^*) \ge t^* \ge V^{\lambda^*}/2$, the factor $2$ between $V^{\lambda^*}$ and
the optimum of variant U is best possible for every $x \in (0,1)$: no policy can be guaranteed more than half of $V^{\lambda^*}$, and
$\ALG(t^*)$ attains half. Exact dynamic programs give $\OPT / V^{\lambda^*} = 0.536$ at $x = 0.9$ and $N = 4000$; the convergence is
logarithmic in $N$. In variant R the searcher can open the sure box first and keep it while it tries the long shots, and then
$\OPT \ge 2 - 5/(2E_N)$, so the gap is a feature of variant U and of policies that decide on the spot. This mirrors Theorem 2
of \citet{QinEtAl2026}. There, for known deadlines, no policy that decides on the spot gets more than half of the best
fixed-order policy that may defer its choice. Here, under random removal, the best policy that decides on the spot gets close to
half of the fixed list that opens the sure box first and keeps it. A proof of a guarantee
$(1/2 + c)\OPT$ in variant U must therefore use a benchmark other than $V^{\lambda^*}$.
\end{remark}

\section{Decay is harmless}
\label{sec:decay}

In this section, as in \citet{AmanatidisEtAl2025}, a box $i$ may have a processing time $\ell_i$: started in round $m$, it is
inspected at the end of round $m + \ell_i$, and the searcher may halt at the end of that round and collect it at once. A random
element $\omega$, independent of the rewards, describes the competitors, and the searcher may observe it in any way. If the
searcher halts at the end of round $\mathcal T$, a box that finished in round $f$ is worth $v_i(V_i, f, \mathcal T, \omega)$; the
searcher collects one finished box, of largest current value, and
\begin{equation}\label{eq:A}
v_i(z, f, f, \omega) = z \quad\text{and}\quad 0 \le v_i(z, f, \mathcal T, \omega) \le z \qquad\text{for all } z \ge 0,\ f \le
\mathcal T,\ \omega.
\end{equation}
Let $\pfix(\sigma, \theta)$ be the strategy of \citet{AmanatidisEtAl2025}: go through the boxes in the order $\sigma$, skip box $i$ if
$r_i \le \theta_i$, and otherwise open it and halt as soon as $V_i > \theta_i$. Let $\mathcal Y(\sigma, \theta) = \E[Y^+_{i^*}]$, where $i^*$ is
the first box in the order with $Y_i > \theta_i$, and $Y^+_{i^*} = 0$ if there is no such box. Let $\pfix^{\mathrm{opt}}$ be
$\pfix$ with the best order and backward induction thresholds.

\begin{proposition}[Decay robustness]\label{prop:decay}
Assume that $\omega$ is independent of the rewards and that \eqref{eq:A} holds. Let $\OPT^\omega$ be the optimum over all
strategies that may observe $\omega$. Then $\OPT^\omega \le \E[\max_i Y_i^+]$ and $\E[u(\pfix(\sigma, \theta))] \ge \mathcal Y(\sigma, \theta)$
for every order $\sigma$ and thresholds $\theta \ge 0$. In particular $\E[u(\pfix^{\mathrm{opt}})] \ge 0.7258\, \OPT^\omega$.
\end{proposition}

The upper bound holds because no collected value exceeds the reward and nothing the searcher observes before opening a box
depends on its reward; the lower bound holds because $\pfix$ collects each box in the round in which it finishes. The constant
comes from the free order prophet inequality of \citet{BubnaChiplunkar2023}. Both conditions are needed
(Proposition~\ref{prop:decay-ce}), and removal of unopened boxes is not covered. Proofs are in Appendix~\ref{app:decay}.

\section{Experiments}
\label{sec:experiments}

All numbers in this section are computed by exact dynamic programs and linear programs on small or structured instances; none
is a proof. Instances have $n \in \{2,\dots,5\}$ boxes; each reward takes $2$ or $3$ distinct integer values in $[0,10]$ with
Dirichlet probabilities, and the cost is uniform in $[0, \E[V_i]]$. For each instance and each $q$ we compute $\OPT$ by dynamic
programming over (present set, best held reward) and the exact value of each strategy. A separately written Monte Carlo
simulator agrees with the exact values within sampling error, and at $q = 0$ the dynamic program agrees with Weitzman's rule.

\begin{figure}[t]
\centering
\includegraphics[width=\textwidth]{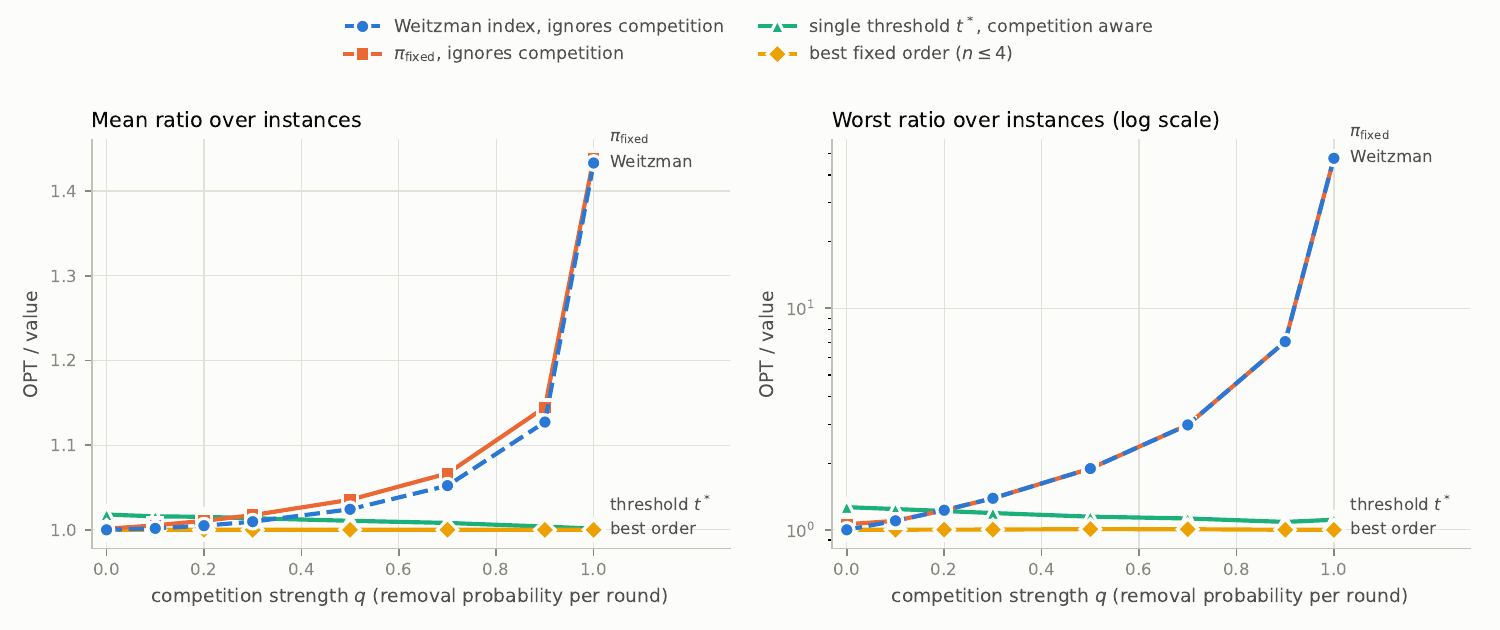}
\caption{Ratio $\OPT \,/\, \text{value}$, where value is the expected utility of each rule, against the removal probability $q$ on
$300$ random instances (removal model, variant R). Left: mean.
Right: worst case, log scale. The two competition-unaware rules have the same worst case and their curves coincide on the right.
``Best order'' is the best strategy that fixes a list of boxes and stops optimally ($n \le 4$ only).}
\label{fig:ratio}
\end{figure}

\paragraph{Ratio against competition strength.} The competition-unaware rules are Weitzman's rule and $\pfix$, both computed as
if $q = 0$. On these instances (Figure~\ref{fig:ratio}) they are near optimal for small $q$ and degrade sharply as $q \to 1$, with
a worst observed ratio of $47.6$ at $q = 1$. The competition-aware threshold $\ALG(t^*)$ stays within $1.27$ of the optimum for
every $q$ on these instances, and the best fixed order strategy within $1.008$. In all $2{,}400$ (instance, $q$) pairs the greedy
opener was optimal and $\ALG(t^*) \ge t^* \ge \OPT/2$. Hill climbing over instances found a worst ratio of $1.9496$ for $\ALG(t^*)$,
attained at $q = 0$ by an instance of the form of the tightness example, and $1.032$ for the best fixed order strategy; the
smallest value of $\ALG(t^*) - t^*$ found was $+0.002\,\OPT$. Both sides of \eqref{eq:cov} were evaluated by exact recursions in
double precision for $400{,}000$ random and adversarial choices of up to $8$ boxes; the smallest difference was
$-1.1 \times 10^{-16}$, which is zero up to rounding. Robustness checks for identical boxes, variant U and other removal rules
are in Appendix~\ref{app:numerics}.

\begin{table}[t]
\centering
\small
\setlength{\tabcolsep}{4pt}
\resizebox{\ifdim\width>\linewidth\linewidth\else\width\fi}{!}{%
\begin{tabular}{lcccc}
\toprule
Pairs with $q > 0$ & $\ALG(t^*)$ & $\sigma_v$ & $\sigma_p$ & Below $1 - 1/e$ \\
\midrule
(a) holds, $1{,}842$ pairs & $1.430$ & $1.193$ & $1.193$ & $0/0/0$ \\
(a) fails, $258$ pairs & $1.380$ & $47.6$ & $1.147$ ($8.37$) & $0/70/0$ ($21$) \\
\bottomrule
\end{tabular}}
\caption{Worst ratio $\OPT/\text{value}$ in variant U on the instances of Figure~\ref{fig:ratio}. For $\sigma_p$ the first
number uses the best order among boxes with tied penalties, the number in brackets a fixed tie-break by $\sigma_v$'s key. The
last column counts pairs below $(1 - 1/e)\OPT$ for $\ALG(t^*)$, $\sigma_v$ and $\sigma_p$, in this order; the bracketed count is for
$\sigma_p$ with the fixed tie-break.}
\label{tab:bu}
\end{table}

\paragraph{Comparison with the Lagrangian priority policy.} We implemented the policy of \citet{BrownUru2024} for free
acquisition and a common removal rate. We solve their one-dimensional dual exactly over the kinks of its convex piecewise linear
objective. As their policy prescribes, it accepts a reward equal to the threshold with the probability given by complementary
slackness. This randomization is needed. A variant that accepted only rewards strictly above the threshold, which is not their
policy, did not satisfy their bound on instances with an atom at the threshold. We use both of their orders and their
enhancement that takes the best remaining explored reward at the end. Their Theorem 2 bound \citep{BrownUru2023SSRN} held whenever
their condition (a) held or $q = 0$. Where condition (a) holds, their policy is better (Table~\ref{tab:bu}). Its worst ratio is
$1.193$, against $1.430$ for $\ALG(t^*)$, and it is at least as good on $1{,}586$ of the $1{,}842$ pairs. Where the condition
fails, $\sigma_v$ reached a ratio of $47.6$. It fell below $1 - 1/e$ of the optimum on $70$ pairs, and $\ALG(t^*)$ did not on these
instances. When the condition fails, the penalties are often tied at the dual optimum ($100$ pairs), and then the tie-break
matters. Appendix~\ref{app:numerics} gives two families on which each order loses a large factor.

\section{Open problems and limitations}
\label{sec:open}

\paragraph{An unconditional $1 - 1/e$.} The open challenge of \citet{BrownUru2024}, still open in \citet{Uru2026}, is a
guarantee of $1 - 1/e$ for heterogeneous boxes with costs. Against their bound it is impossible (Proposition~\ref{prop:gap}).
A natural time-indexed linear program (Appendix~\ref{app:timelp}) collapses to the ex ante relaxation, which ignores timing, when
boxes of value zero are added (Lemma~\ref{lem:fillers}). The greedy order with the best single threshold can fall below $1 - 1/e$
even without removal (Proposition~\ref{prop:btfail}, a computation on about $1.1 \times 10^7$ boxes). No block-wise policy
is enough (Theorem~\ref{thm:static}).

\paragraph{Beating one half.} Even a guarantee of $(1/2 + c)\,\OPT$ for some constant $c > 0$ is open, to our knowledge. By
Theorem~\ref{thm:static} such a policy must treat some identical boxes differently, and by Proposition~\ref{prop:halfgap} its proof
cannot go through the bound of \citet{BrownUru2024}.

\paragraph{Two-point rewards.} For two-point boxes (sure boxes included, $p_i = 1$), $w_i(t) = p_i(r_i - t)^+$, and we conjecture
the following.

\begin{conjecture}\label{conj:union}
For two-point rewards under a common removal rate, the better of the greedy order by $p_i(r_i - t)$ and the order by
reservation value, each with its best single threshold and with the best order among boxes of equal key, obtains at least
$1 - 1/e$ of the best policy that accepts or discards each reward on the spot.
\end{conjecture}

With ties broken by box parameters instead, both orders keep identical boxes together, and Theorem~\ref{thm:static} refutes the
statement; with the best tie-break it remains open. The restriction to two-point rewards matters. In the example of \citet[Theorem 2]{SamuelCahn1984}, we computed that every policy
that accepts the first reward above a fixed threshold obtains $0.5045$ of the best accept-or-discard policy. There a threshold below the middle value stops at the first
middle value, and a threshold above it gives up the middle values that the optimal policy collects late; for general rewards the
threshold must accept a reward equal to it only with some probability, as in \citet{BrownUru2024}. Under adversarial search with
up to seven boxes and any removal rate, the better of the two orders obtained at least $0.894$ of the best accept-or-discard
policy. All evidence for the conjecture uses two-point rewards and at most seven boxes, so it cannot exhibit failures
that, as in Theorem~\ref{thm:static}, need large groups.

\paragraph{Evidence on candidate policies.} The following are computations only. Consider the policy that, in each round,
opens the box that is best if followed by the best single-threshold list of the remaining boxes. This one-step lookahead is
computable in polynomial time. It obtained at least $0.993$ of the optimum on $41{,}380$ random instances with eight boxes and in
adversarial searches. It obtained exactly the optimum on all but $150$ of the random ones. In a limit model of very large groups,
groups act as deadlines and the optimum is a backward recursion over time. There adversarial search found a ratio of $0.875$.

\paragraph{Other directions.} One direction is randomized single-threshold rules for heterogeneous boxes under removal. Another
is a theorem that matches the computed performance of the best fixed order, which stayed within $1.032$ of the optimum in
Section~\ref{sec:experiments}. Removal that is not memoryless, or that differs across boxes, is open. So is an unknown removal
rate. Strategic rivals are a further direction. Finally, removal that depends on rewards leaks information, as in
Proposition~\ref{prop:decay-ce}(a), and leads towards Pandora's box with correlated rewards \citep{ChawlaEtAl2020}.

\paragraph{Limitations.} In variant U the removal model is a special case of the model of \citet{BrownUru2024}, whose guarantee is stronger
than ours whenever their condition holds; our contribution there is unconditionality, with a weaker constant. Propositions
\ref{prop:split}, \ref{prop:gap} and \ref{prop:btfail} and Conjecture~\ref{conj:union} rest on exact computations, on very large but
structured instances in the case of Propositions~\ref{prop:split} and~\ref{prop:btfail}. The random experiments use at most five
boxes because they rely on exact dynamic programming, and the larger instances were found by search, so we do not know how
typical they are. The decay result extends an existing proof and uses no new technique.

\paragraph{AI assistance.} AI tools were used to generate numerical test cases, to check results the author derived, to verify references, to help edit the text for clarity, to formalize proofs into tight mathematical notation, and to assist with \LaTeX{} typesetting. All results, proofs and arguments are the author's. The author is responsible for the content.

\bibliographystyle{plainnat}
\bibliography{refs}

@article{AmanatidisEtAl2025,
  author  = {Georgios Amanatidis and Ben Berger and Tomer Ezra and Michal Feldman and Federico Fusco and Rebecca Reiffenh{\"a}user and Artem Tsikiridis},
  title   = {{Pandora's} Box Problem With Time Constraints},
  journal = {Artificial Intelligence},
  volume  = {349},
  pages   = {104426},
  year    = {2025},
  doi     = {10.1016/j.artint.2025.104426}
}

@inproceedings{AmanatidisEtAl2024,
  author    = {Georgios Amanatidis and Federico Fusco and Rebecca Reiffenh{\"a}user and Artem Tsikiridis},
  title     = {{Pandora's} Box Problem Over Time},
  booktitle = {Web and Internet Economics (WINE 2024)},
  series    = {Lecture Notes in Computer Science},
  volume    = {15534},
  pages     = {494--512},
  publisher = {Springer},
  year      = {2026},
  doi       = {10.1007/978-3-032-08560-3_28}
}

@article{Weitzman1979,
  author  = {Martin L. Weitzman},
  title   = {Optimal Search for the Best Alternative},
  journal = {Econometrica},
  volume  = {47},
  number  = {3},
  pages   = {641--654},
  year    = {1979},
  doi     = {10.2307/1910412}
}

@article{SamuelCahn1984,
  author  = {Ester Samuel-Cahn},
  title   = {Comparison of Threshold Stop Rules and Maximum for Independent Nonnegative Random Variables},
  journal = {The Annals of Probability},
  volume  = {12},
  number  = {4},
  pages   = {1213--1216},
  year    = {1984},
  doi     = {10.1214/aop/1176993150}
}

@inproceedings{KleinbergWaggonerWeyl2016,
  author    = {Robert Kleinberg and Bo Waggoner and E. Glen Weyl},
  title     = {Descending Price Optimally Coordinates Search},
  booktitle = {Proceedings of the 2016 ACM Conference on Economics and Computation (EC)},
  pages     = {23--24},
  year      = {2016},
  doi       = {10.1145/2940716.2940760}
}

@inproceedings{BubnaChiplunkar2023,
  author    = {Archit Bubna and Ashish Chiplunkar},
  title     = {Prophet Inequality: Order Selection Beats Random Order},
  booktitle = {Proceedings of the 24th ACM Conference on Economics and Computation (EC)},
  year      = {2023},
  doi       = {10.1145/3580507.3597687},
  note      = {arXiv:2211.04145}
}

@inproceedings{BergerEtAl2024,
  author    = {Ben Berger and Tomer Ezra and Michal Feldman and Federico Fusco},
  title     = {{Pandora's} Problem with Deadlines},
  booktitle = {Proceedings of the AAAI Conference on Artificial Intelligence},
  volume    = {38},
  pages     = {20337--20343},
  year      = {2024},
  doi       = {10.1609/aaai.v38i18.30015}
}

@misc{QinEtAl2026,
  author = {Shenyu Qin and Yuhao Zhang and Chihao Zhang and Zixuan Zhu},
  title  = {A $1/2$-Approximation for {Pandora's} Problem with Deadlines},
  year   = {2026},
  note   = {arXiv:2610.13775v2}
}

@inproceedings{EzraFeldmanKupfer2021,
  author    = {Tomer Ezra and Michal Feldman and Ron Kupfer},
  title     = {Prophet Inequality with Competing Agents},
  booktitle = {Algorithmic Game Theory (SAGT 2021)},
  series    = {Lecture Notes in Computer Science},
  volume    = {12885},
  pages     = {112--123},
  publisher = {Springer},
  year      = {2021},
  doi       = {10.1007/978-3-030-85947-3_8}
}

@inproceedings{EzraFeldmanKupfer2020,
  author    = {Tomer Ezra and Michal Feldman and Ron Kupfer},
  title     = {On a Competitive Secretary Problem with Deferred Selections},
  booktitle = {Proceedings of the Thirtieth International Joint Conference on Artificial Intelligence (IJCAI)},
  pages     = {175--181},
  year      = {2021},
  doi       = {10.24963/ijcai.2021/25}
}

@article{GensbittelPizarroRenault2021,
  author  = {Fabien Gensbittel and Dana Pizarro and J{\'e}r{\^o}me Renault},
  title   = {Competition and Recall in Selection Problems},
  journal = {Dynamic Games and Applications},
  volume  = {14},
  number  = {4},
  pages   = {806--845},
  year    = {2024},
  doi     = {10.1007/s13235-023-00539-2}
}

@article{FershtmanRubinstein1997,
  author  = {Chaim Fershtman and Ariel Rubinstein},
  title   = {A Simple Model of Equilibrium in Search Procedures},
  journal = {Journal of Economic Theory},
  volume  = {72},
  number  = {2},
  pages   = {432--441},
  year    = {1997},
  doi     = {10.1006/jeth.1996.2226}
}

@article{Thomas2011,
  author  = {Caroline D. Thomas},
  title   = {Strategic Experimentation with Congestion},
  journal = {American Economic Journal: Microeconomics},
  volume  = {13},
  number  = {1},
  pages   = {1--82},
  year    = {2021},
  doi     = {10.1257/mic.20170187}
}

@article{AlijaniEtAl2020,
  author  = {Reza Alijani and Siddhartha Banerjee and Sreenivas Gollapudi and Kamesh Munagala and Kangning Wang},
  title   = {Predict and Match: Prophet Inequalities with Uncertain Supply},
  journal = {Proceedings of the ACM on Measurement and Analysis of Computing Systems},
  volume  = {4},
  number  = {1},
  pages   = {4:1--4:23},
  year    = {2020},
  doi     = {10.1145/3379470}
}

@inproceedings{GiambartolomeiEtAl2024,
  author    = {Giordano Giambartolomei and Frederik Mallmann-Trenn and Raimundo Saona},
  title     = {{IID} Prophet Inequality with Random Horizon: Going Beyond Increasing Hazard Rates},
  booktitle = {52nd International Colloquium on Automata, Languages, and Programming (ICALP 2025)},
  series    = {Leibniz International Proceedings in Informatics (LIPIcs)},
  volume    = {334},
  pages     = {87:1--87:21},
  year      = {2025},
  doi       = {10.4230/LIPIcs.ICALP.2025.87}
}

@misc{XuGhugePerezSalazar2024,
  author = {Yihua Xu and Rohan Ghuge and Sebastian Perez-Salazar},
  title  = {Sequential Selection with Expirations},
  year   = {2024},
  note   = {arXiv:2406.15691}
}

@inproceedings{BenomarEtAl2024,
  author    = {Ziyad Benomar and Dorian Baudry and Vianney Perchet},
  title     = {Lookback Prophet Inequalities},
  booktitle = {Advances in Neural Information Processing Systems (NeurIPS)},
  year      = {2024},
  note      = {arXiv:2406.06805}
}

@misc{MartinezEtAl2026,
  author = {Emile Martinez and Felipe Garrido-Lucero and Umberto Grandi and Sebasti{\'a}n P{\'e}rez-Salazar},
  title  = {Prophet Inequalities with Delayed and Uncertain Acceptance},
  year   = {2026},
  note   = {arXiv:2603.21740}
}

@inproceedings{CorreaEtAl2025,
  author    = {Jos{\'e} Correa and Sebasti{\'a}n P{\'e}rez-Salazar and Dana Pizarro and Bruno Ziliotto},
  title     = {Residual Prophet Inequalities},
  booktitle = {Proceedings of the 26th ACM Conference on Economics and Computation (EC)},
  year      = {2025},
  doi       = {10.1145/3736252.3742505},
  note      = {arXiv:2507.17391}
}

@article{BeyhaghiCai2023,
  author  = {Hedyeh Beyhaghi and Linda Cai},
  title   = {Recent Developments in {Pandora's} Box Problem: Variants and Applications},
  journal = {SIGecom Exchanges},
  volume  = {21},
  number  = {1},
  pages   = {20--34},
  year    = {2023},
  note    = {arXiv:2308.12242}
}

@inproceedings{ChawlaEtAl2020,
  author    = {Shuchi Chawla and Evangelia Gergatsouli and Yifeng Teng and Christos Tzamos and Ruimin Zhang},
  title     = {{Pandora's} Box with Correlations: Learning and Approximation},
  booktitle = {IEEE 61st Annual Symposium on Foundations of Computer Science (FOCS)},
  pages     = {1214--1225},
  year      = {2020},
  doi       = {10.1109/FOCS46700.2020.00116}
}

@inproceedings{DingEtAl2023,
  author    = {Bolin Ding and Yiding Feng and Chien-Ju Ho and Wei Tang and Haifeng Xu},
  title     = {Competitive Information Design for {Pandora's} Box},
  booktitle = {Proceedings of the ACM-SIAM Symposium on Discrete Algorithms (SODA)},
  pages     = {353--381},
  year      = {2023},
  doi       = {10.1137/1.9781611977554.ch15}
}

@inproceedings{BowersWaggoner2022,
  author    = {Robin Bowers and Bo Waggoner},
  title     = {High-Welfare Matching Markets via Descending Price},
  booktitle = {Web and Internet Economics (WINE 2023)},
  series    = {Lecture Notes in Computer Science},
  volume    = {14413},
  pages     = {59--76},
  publisher = {Springer},
  year      = {2024},
  doi       = {10.1007/978-3-031-48974-7_4}
}

@article{BrownUru2024,
  author  = {David B. Brown and Cagin Uru},
  title   = {Sequential Search with Acquisition Uncertainty},
  journal = {Management Science},
  volume  = {70},
  number  = {11},
  pages   = {7712--7729},
  year    = {2024},
  doi     = {10.1287/mnsc.2022.00203}
}

@phdthesis{Uru2026,
  author = {Cagin Uru},
  title  = {Essays in Sequential Search},
  school = {Duke University},
  year   = {2026}
}

@misc{BrownUru2023SSRN,
  author       = {David B. Brown and Cagin Uru},
  title        = {Sequential Search with Acquisition Uncertainty},
  howpublished = {SSRN working paper 4014841},
  url          = {https://papers.ssrn.com/sol3/papers.cfm?abstract_id=4014841},
  month        = jul,
  year         = {2023}
}

@inproceedings{FuLiXu2018,
  author    = {Hao Fu and Jian Li and Pan Xu},
  title     = {A {PTAS} for a Class of Stochastic Dynamic Programs},
  booktitle = {45th International Colloquium on Automata, Languages, and Programming (ICALP 2018)},
  series    = {Leibniz International Proceedings in Informatics (LIPIcs)},
  volume    = {107},
  pages     = {56:1--56:14},
  year      = {2018},
  doi       = {10.4230/LIPIcs.ICALP.2018.56}
}

@inproceedings{SegevSingla2021,
  author    = {Danny Segev and Sahil Singla},
  title     = {Efficient Approximation Schemes for Stochastic Probing and Prophet Problems},
  booktitle = {Proceedings of the 22nd ACM Conference on Economics and Computation (EC)},
  pages     = {793--794},
  year      = {2021},
  doi       = {10.1145/3465456.3467614}
}

@article{Doval2018,
  author  = {Laura Doval},
  title   = {Whether or Not to Open {Pandora's} Box},
  journal = {Journal of Economic Theory},
  volume  = {175},
  pages   = {127--158},
  year    = {2018},
  doi     = {10.1016/j.jet.2018.01.005}
}

@inproceedings{BeyhaghiKleinberg2019,
  author    = {Hedyeh Beyhaghi and Robert Kleinberg},
  title     = {{Pandora's} Problem with Nonobligatory Inspection},
  booktitle = {Proceedings of the 2019 ACM Conference on Economics and Computation (EC)},
  pages     = {131--132},
  year      = {2019},
  doi       = {10.1145/3328526.3329626},
  note      = {arXiv:1905.01428}
}

\appendix
\section{Proofs of the main results}
\label{app:proofs}

\subsection{Proofs for Section~\ref{sec:half}: the upper bound and the threshold rule}
\label{app:upper}

Throughout, $Y_i = \min(V_i, r_i)$ and we use two identities. First, $V_i = Y_i + (V_i - r_i)^+$. Second, if $I_i$ is the
indicator that box $i$ is opened (started, when there are processing times as in Section~\ref{sec:decay}) and $I_i$ is
independent of $V_i$, then $\E[I_i c_i] = \E[I_i]\,\E[(V_i - r_i)^+] =
\E[I_i (V_i - r_i)^+]$; for $c_i = 0$ both sides vanish since $r_i$ is the top of the support.

\paragraph{Removal rules and openers.} Removal acts at the end of each round in which the searcher continues, on the set $B$ of
present unopened boxes other than the one just opened, and keeps a random subset $\mathrm{thin}(B)$. We assume the same rule in
every round, independence from rewards, from the searcher's coins and from the removal of held boxes, and exchangeability: for
every relabeling $\phi$ of the boxes, $\mathrm{thin}(\phi(B))$ has the law of $\phi(\mathrm{thin}(B))$. We realize removal by an
independent family $(T_{m,B})$ with $T_{m,B} \sim \mathrm{thin}(B)$. An opener opens one present box per round or stops for good,
and may use one random element $Z$ independent of the whole family $(T_{m,B})$.

\begin{proof}[Proof of Lemma~\ref{lem:upper}]
\emph{Step 1 (bound by an opener).} Fix a strategy $\pi$ and $t \ge 0$. Let $I_i$ indicate that $\pi$ opens box $i$, and let
$\chi_i \le I_i$ mark the box it keeps, so $\sum_i \chi_i \le 1$; in variant U a box may be gone, which only lowers the collected
value. Then $u(\pi) \le \sum_i (\chi_iV_i - I_ic_i)$. Opening $i$ is independent of $V_i$ because removal ignores rewards, so by
the two identities $\E[\chi_iV_i - I_ic_i] = \E[\chi_iY_i] + \E[(\chi_i - I_i)(V_i - r_i)^+] \le \E[\chi_iY_i]$, and hence
$\E[u(\pi)] \le \E[\sum_i \chi_i Y_i^+]$. Pointwise $y \le t + (y - t)^+$ and $(Y_i^+ - t)^+ = (Y_i - t)^+$, so $\sum_i \chi_iY_i^+ \le t + \sum_i I_i (Y_i -
t)^+$. Since opening $i$ is independent of $V_i$, $\E[u(\pi)] \le t + \sum_i \Prob[\pi \text{
opens } i]\, w_i(t)$. The present sets and openings of $\pi$ form an opener with $Z$ consisting of $\pi$'s coins, all rewards and
the removal coins of held boxes, which is independent of $(T_{m,B})$.

\emph{Step 2 (the opener problem).} Let $W(\emptyset) = 0$ and $W(A) = \max\{0, \max_{i\in A} Q(A,i)\}$ with $Q(A,i) = w_i +
\E[W(\mathrm{thin}(A\setminus\{i\}))]$. By induction on $|A|$, every opener started at $A$ has value at most $W(A)$: conditional
on $Z$, after opening $i$ the next present set is $T_{1,A\setminus\{i\}}$, independent of $Z$, and the rest of the run is an
opener on a smaller set whose information is independent of the remaining family.

\emph{Step 3 (swap).} Let $i, j \notin B$ with $w_i \ge w_j$ and let $\phi$ be the swap of $i$ and $j$. Running an opener for
$B + j$ on $B + i$ through $\phi$ produces, by induction over rounds and exchangeability, present sets with the law of the
$\phi$-image of the original ones, so its value is the original value plus $(w_i - w_j)\Prob[j \text{ opened}]$. Applying this
in both directions gives $0 \le W(B+i) - W(B+j) \le w_i - w_j$.

\emph{Step 4 (greedy is optimal).} For $i, j \in A$ with $w_i \ge w_j$, let $R = A\setminus\{i,j\}$ and $S = \mathrm{thin}(R +
j)$, so that $\mathrm{thin}(R + i)$ has the law of $\phi(S)$. If $j \notin S$ then $\phi(S) = S$; otherwise Step 3 gives
$W(\phi(S)) - W(S) \le w_i - w_j$. Hence $\E[W(\mathrm{thin}(A\setminus\{j\}))] - \E[W(\mathrm{thin}(A\setminus\{i\}))] \le w_i -
w_j$, that is, $Q(A,i) \ge Q(A,j)$. Also $Q(A,i) \ge w_i \ge 0$, so opening the heaviest present box is always optimal, and by
induction the greedy opener attains $W$. Together with Step 1, $\E[u(\pi)] \le t + W^*(t)$.
\end{proof}

\begin{proof}[Proof of Theorem~\ref{thm:conditional}]
Write $t = t^*$, $p_i = p_i(t)$ and $w_i = w_i(t)$.

\emph{Existence of $t^*$.} Each priority order defines an opener whose value is a fixed nonnegative combination of the
$w_i(t)$, and by Lemma~\ref{lem:upper} $W^*(t)$ is the maximum of these $n!$ combinations. So $W^*$ is continuous and
nonincreasing, and $t - W^*(t)$ is continuous and strictly increasing, nonpositive at $0$ and positive for $t > \max(0, \max_i
r_i)$. If $t^* = 0$ then $\max_i w_i(0) \le W^*(0) = 0$, no box is eligible, and $\OPT \le 0$; so assume $t^* > 0$.

\emph{Lower bound on $\ALG$.} For an eligible box, $p_i > 0$ forces $r_i > t$, so $V_i > t$ if and only if $Y_i > t$. Let $R_i$
be the event that $\ALG$ opens $i$; it is independent of $V_i$. When $\ALG$ halts after opening $i$ it keeps $V_i$, and the
$(V_i - r_i)^+$ terms cancel by the two identities, as in Step 1 of the proof of Lemma~\ref{lem:upper}, now with
equality: if $i$ is opened and $V_i > r_i$ then $V_i > t$ and $\ALG$ halts at $i$ and keeps it. Using $Y\mathbf{1}[Y>t] = t\mathbf{1}[Y>t] + (Y - t)^+$,
\begin{equation}\label{eq:alg}
\E[u(\ALG)] \ge \sum_i \Prob[R_i](t p_i + w_i) = t\,\Prob[\mathrm{acc}] + \sum_i \Prob[R_i]\, w_i ,
\end{equation}
where $\Prob[\mathrm{acc}] = \sum_i \Prob[R_i] p_i$ is the probability that $\ALG$ accepts some box.

\emph{Comparison with the no-stop run.} $\ALG$ and the no-stop run make the same choices until $\ALG$ halts, so $R_i = G_i \cap
\{Y_j \le t \text{ for all } j \in O_i\}$, where $G_i$ is the event that the no-stop run opens $i$. In the no-stop run the boxes of
$O_i$ are opened in rounds $1, \dots, C_i$, and box $i$ is opened in round $C_i + 1$ exactly when its lifetime $\Lambda_i$ is at least
$C_i + 1$; since $\Lambda_i$ is independent of the lifetimes of earlier boxes, $\Prob[G_i \mid \text{earlier lifetimes}] = x^{C_i}$
(with $0^0 = 1$). The rewards are independent of all lifetimes, so
\begin{align*}
\Prob[R_i] &= \E\Big[x^{C_i}\prod_{j\in O_i}(1-p_j)\Big],\qquad \Prob[G_i] = \E[x^{C_i}],\\
1 - \Prob[\mathrm{acc}] &= \E\Big[\prod_{j \in O}(1-p_j)\Big] \le \E\Big[\prod_{j\in O_i}(1-p_j)\Big],
\end{align*}
where $O \supseteq O_i$ is the set opened by the whole run. By \eqref{eq:cov}, $\Prob[R_i] \ge \Prob[G_i]\,(1 - \Prob[\mathrm{acc}])$.

\emph{Conclusion.} Eligible boxes have $w_i > 0$ and come first in the greedy order, later boxes in a priority order never
affect which earlier boxes are opened, and the remaining boxes have weight $0$; hence $\sum_i \Prob[G_i] w_i = W^*(t)$. By
\eqref{eq:alg}, $\E[u(\ALG)] \ge t\,\Prob[\mathrm{acc}] + (1 - \Prob[\mathrm{acc}])\,W^*(t) = t$, and $\OPT \le t + W^*(t) = 2t$ by
Lemma~\ref{lem:upper}. In variant U, opened boxes may disappear, but this changes neither the no-stop run nor the box kept in the
halting round, and Lemma~\ref{lem:upper} covers variant U.
\end{proof}

\begin{proof}[Proof of Corollary~\ref{cor:identical}]
If all eligible boxes have the same $p$, then $\prod_{j\in O_i}(1-p_j) = (1-p)^{C_i}$. Both $c \mapsto x^c$ and $c \mapsto
(1-p)^c$ are nonincreasing, so for an independent copy $C'$ of $C_i$ we have $(x^{C_i} - x^{C'})((1-p)^{C_i} - (1-p)^{C'}) \ge 0$
pointwise; taking expectations gives \eqref{eq:cov}. At $q = 0$, $x^{C_i} = 1$ and \eqref{eq:cov} holds with equality.
\end{proof}

\subsection{Proof of Lemma~\ref{lem:cov} and tightness in Theorem~\ref{thm:main}}
\label{app:cov}

We use the convention $0^0 = 1$ for all powers. If $x \in \{0, 1\}$ then $C_k$ is deterministic and both claims are trivial, so
let $0 < x < 1$ and write $y_c = 1 - x^c$ for $c \ge 0$ and $y_c = 0$ for $c < 0$.

\paragraph{The law of $C_k$.} Let $P_k(c) = \Prob[C_k = c]$. Then $P_1$ is the point mass at $0$ and $P_{k+1}(c) = y_c P_k(c) +
x^{c-1} P_k(c-1)$. For $k \ge 2$ the support of $C_k$ is $\{1, \dots, k-1\}$.

\paragraph{A log-concave reweighting.} Let $\kappa^{(k)}_c = P_k(c)\prod_{j=1}^{c} y_j / x^{j-1}$. A direct computation gives
$\kappa^{(k+1)}_c = y_c\,(\kappa^{(k)}_{c-1} + \kappa^{(k)}_c)$. Call a nonnegative sequence LC if $a_c^2 \ge a_{c-1}a_{c+1}$ for all $c$
and its support is an interval. If $a$ is LC then $(a_{c-1} + a_c)_c$ is LC, since
$b_c^2 - b_{c-1}b_{c+1} = (a_{c-1}^2 - a_{c-2}a_c) + (a_c^2 - a_{c-1}a_{c+1}) + (a_{c-1}a_c - a_{c-2}a_{c+1})$ and the last
bracket is nonnegative by the ratio form of log-concavity. Products of LC sequences are LC. Finally $(y_c)$ is LC because
$y_c^2 - y_{c-1}y_{c+1} = x^{c-1}(1-x)^2 \ge 0$ for $c \ge 1$. By induction every $\kappa^{(k)}$ is LC.

\paragraph{Posterior of the last step.} For $k \ge 2$ and $c \in \{1, \dots, k\}$ let $\psi_c = \Prob[J_k = 1 \mid C_{k+1} = c] =
x^{c-1}P_k(c-1) / (x^{c-1}P_k(c-1) + y_cP_k(c))$. Then $\psi_1 = 0$, $\psi_k = 1$, and for $2 \le c \le k-1$, $\psi_c =
\kappa^{(k)}_{c-1}/(\kappa^{(k)}_{c-1} + \kappa^{(k)}_c)$, which is nondecreasing in $c$ because the ratio $\kappa^{(k)}_{c-1}/\kappa^{(k)}_c$
is nondecreasing by log-concavity. So $\psi$ is nondecreasing.

\paragraph{Monotonicity.} Let $H_k(c) = \E[\Pi_k \mid C_k = c]$. Conditioning on the last step, $H_{k+1}(c) = (1-\psi_c)H_k(c)
+ \psi_c s_k H_k(c-1)$, where terms with weight $0$ are dropped. Assume that $H_k$ is nonincreasing, which is true for $k \le 2$,
where the support is a single point. The difference $D = H_{k+1}(c) - H_{k+1}(c+1)$ is affine in $s_k$. For $s_k = 1$,
$H_{k+1}(c) \ge H_k(c) \ge H_{k+1}(c+1)$, because each is an average of neighbouring values of the nonincreasing $H_k$ (with
$\psi_1 = 0$ and $\psi_k = 1$ at the ends). For $s_k = 0$, $H_{k+1}(c+1) = (1 - \psi_{c+1})H_k(c+1) \le (1-\psi_c)H_k(c) =
H_{k+1}(c)$, using $H_k \ge 0$, the monotonicity of $H_k$ and $\psi_{c+1} \ge \psi_c$ (and $H_{k+1}(k) = 0$ if $c + 1 = k$). So
$D \ge 0$ for all $s_k \in [0,1]$.

\paragraph{The inequality.} $\E[x^{C_k}\Pi_k] = \E[x^{C_k}H_k(C_k)] \ge \E[x^{C_k}]\,\E[H_k(C_k)] = \E[x^{C_k}]\,\E[\Pi_k]$ by
Chebyshev's association inequality, since both $c \mapsto x^c$ and $H_k$ are nonincreasing.

\paragraph{Link to the no-stop run.} In the removal model there is no removal before round $1$, one removal step after each
round in which the run continues, and a gone box is skipped without using a round. Unopened boxes have independent geometric
lifetimes, independent of the rewards; variant U only removes opened boxes. So list box $k$ is opened exactly when its
lifetime is at least $C_k + 1$, which has conditional probability $x^{C_k}$ given the earlier lifetimes.

\paragraph{Tightness in Theorem~\ref{thm:main}.} At $q = 0$, take box $A$ with $V = 1$ surely and box $B$ with $V = M$ with probability $\varepsilon$ and $0$
otherwise, both with cost $0$, and $\varepsilon M = 1 + 2\varepsilon$. For $1 \le t \le M$, $W^*(t) = \varepsilon(M - t)$, so $t^* =
(1+2\varepsilon)/(1+\varepsilon) > 1$, box $A$ is not eligible, $\E[u(\ALG(t^*))] = \varepsilon M = 1 + 2\varepsilon$, and $\OPT =
\E[\max(Y_A, Y_B)] = 2 + \varepsilon$.
For $0 < q < 1$, take this example with box $A$ replaced by $N$
copies. For $t \ge 1$ the copies have $w = 0$, so $t^*$ and $\ALG(t^*)$ are unchanged ($\E[u] = 1 + 2\varepsilon$), while opening
$B$ and then any surviving copy gives $\OPT \ge \varepsilon M + (1-\varepsilon)(1 - q^N)$; the ratio tends to $2$ as $N \to \infty$
and $\varepsilon \to 0$. For $q = 1$, take box $1$ worth $1 + 1/p$ with probability $p$ (and $0$ otherwise) and box $2$ worth $2 -
\delta$ surely, with zero costs. Then $w_1(1) = 1$, $w_2(1) = 1 - \delta$, $W^*(t) = \max_i w_i(t)$ at $q = 1$, so $t^* = 1$;
$\ALG$ opens box $1$ and obtains $1 + p$, after which box $2$ is gone, while $\OPT \ge 2 - \delta$.

\subsection{Proof of Theorem~\ref{thm:static}}
\label{app:static}

Let $L(n) = \log_{1/x}(1 + n\beta)$. Consider the no-stop run of any list started at clock $c_0$, and let $C_k$ be the number
of boxes opened before the $k$-th list box ($C_1 = c_0$), so that $\Prob[J_k = 1 \mid \text{past}] = x^{C_k}$. Parts (a) and (b)
of the following lemma, at $c_0 = 0$, are Lemma~\ref{lem:countingid}.

\begin{lemma}[Counting]\label{lem:counting}
(a) $\E[x^{-C_{n+1}}] = x^{-c_0} + n\beta$. (b) $\E[C_{n+1} - c_0] \le L(n)$. (c) For $c_0 = 0$, $d_k = \E[x^{C_k}]$ is
nonincreasing and $n\, d_{n+1} \le L(n)$. (d) For $c_0 = 0$ and $\Omega \ge 1$, $\Prob[C_{n+1} \ge L(n) + \log_{1/x}\Omega] \le
1/\Omega$. (e) For $c_0 = 0$ and every integer $d \ge 1$, $\Prob[C_{n+1} < d] \le \Prob[\mathrm{Bin}(n, x^d) < d]$.
\end{lemma}

\begin{proof}
(a) $\E[x^{-C_{k+1}} \mid C_k] = (1 - x^{C_k})x^{-C_k} + x^{C_k} x^{-C_k - 1} = x^{-C_k} + \beta$; induct. (b) By (a),
$\E[x^{-(C_{n+1} - c_0)}] = 1 + n\beta x^{c_0} \le 1 + n\beta$, and $y \mapsto x^{-y}$ is convex, so Jensen's inequality gives the
claim. (c) $d_{k+1} = \E[x^{C_k} x^{J_k}] \le d_k$, and $\sum_{k \le n} d_k = \E[C_{n+1}] \le L(n)$ by (b). (d) Markov's
inequality for $x^{-C_{n+1}}$ and (a). (e) Let $\Upsilon_1, \Upsilon_2, \dots$ be independent uniform on $[0,1]$, and set $J_k = \mathbf 1\{\Upsilon_k \le
x^{C_k}\}$ and $U_k = \mathbf 1\{\Upsilon_k \le x^d\}$, so the $U_k$ are independent $\mathrm{Bernoulli}(x^d)$. Whenever $C_k < d$ we have
$J_k \ge U_k$. On $\{C_{n+1} < d\}$ this holds for every $k \le n$, so $C_{n+1} = \sum_k J_k \ge \sum_k U_k$ there, and
$\Prob[C_{n+1} < d] \le \Prob[\sum_k U_k < d]$.
\end{proof}

We use the instance of Example~\ref{ex:instance}: group A has $n$ boxes worth $R = 1/s$ with probability $p = s/L(n)$ (else $0$),
so $R\,p\,L(n) = 1$, and group B has $N_B = \lceil n/L(n)^2 \rceil$ boxes worth $1$; costs are zero.

\paragraph{Upper bound for the class.} Let $\pi$ be block-wise. A policy that stops opens a subset of the boxes that
the no-stop run of its list opens, and what it collects is at most the largest reward among them. So it suffices to bound the
expected largest opened reward in the no-stop run; the bounds below hold for any stopping rule, in variant R (with recall) and
hence in variant U. If the list contains only the B group, this is at most $1$. If it contains only the A group, it is at most
$R\,p\,\E[\#\text{A opened}] \le R\,p\,L(n) = 1$ by (b). If the list has A before B, it is at most $R\,p\,\E[\#\text{A opened}] +
\Prob[\text{some B box is present at its turn}] \le 1 + N_B\, d_{n+1} \le 1 + N_B L(n)/n \le 1 + 1/L(n) + L(n)/n$ by (b) and (c),
since every B box is reached at a clock at least $C_{n+1}$. If the list has B before A, the largest opened reward is at most $1 +
R\,\mathbf 1\{\text{some opened A box pays } R\}$. Let $C'$ be the clock when the no-stop run reaches the A group. Given $C'$, (a)
applied from clock $C'$ and Jensen's inequality bound the expected number of A boxes opened by $\log_{1/x}(1 + n\beta x^{C'})$.
Since $y \mapsto \log(1 + ay)$ is concave, its expectation is at most $\log_{1/x}(1 + n\beta\, \E[x^{C'}])$, and $\E[x^{C'}] =
d_{N_B + 1} \le L(N_B)/N_B \le L(n)^3/n$ by (c), $L(N_B) \le L(n)$ and $N_B \ge n/L(n)^2$. So the value is at most $1 + R\,p\,
\log_{1/x}(1 + \beta L(n)^3) = 1 + \log_{1/x}(1 + \beta L(n)^3)/L(n)$, which is $1 + o(1)$. Finally $\ALG(t)$: for $t < 1$ it
accepts every positive reward, and with ties broken by box parameters each group stays one block, so it is in the class; for $1
\le t < R$ only the A boxes are eligible, it never rejects a positive reward, and its value is at most $R\,p\,L(n) = 1$; for $t
\ge R$ it opens nothing.

\paragraph{Lower bound for the optimum.} Let $M = \lceil N_B/L(n)^2 \rceil$ and consider the list of $M$ boxes of A followed by
the B group, accepting every positive reward. Let $D = C_{M+1}$ be the number of A boxes it opens if it never stops. Rewards are
independent of $D$, so its value is $R\,\E[1 - (1-p)^D] + \E[(1-p)^D\, \mathbf 1\{\text{some B box is present}\}]$. For an
integer $d$, $R\,\E[1 - (1-p)^D] \ge R\,\Prob[D \ge d]\,(pd - p^2 d^2/2) = \Prob[D \ge d]\,\frac{d}{L(n)}\,(1 - \frac{sd}{2L(n)})$.
Given $D$, every B box is present at its turn independently with probability $x^D$, so with $c^* = L(M) + \log_{1/x}\Omega$,
using $(1-p)^D \ge 1 - pD$ and (b), (d),
\begin{align*}
\E\big[(1-p)^D \mathbf 1\{\cdot\}\big] &\ge (1 - 1/\Omega)\Big(1 - \exp\big(-\tfrac{N_B}{\Omega(1 + M\beta)}\big)\Big) - p\,L(M)\\
&\ge (1 - 1/\Omega)\Big(1 - \exp\big(-\tfrac{N_B}{\Omega(1 + M\beta)}\big)\Big) - s.
\end{align*}
Take $\Omega = L(n)$ and $d = \lceil (1 - \eta) L(M) \rceil$ with $\eta = L(M)^{-1/2}$. As $n \to \infty$: $L(M) = L(n) -
O(\log L(n))$, so $L(M)/L(n) \to 1$; $N_B/(\Omega(1 + M\beta)) \to \infty$; and $M x^d \ge x M(1 + M\beta)^{-(1 - \eta)}$ grows
like $e^{\Theta(\sqrt{L(M)})}$, much faster than $d$, so $\Prob[D < d] \le \Prob[\mathrm{Bin}(M, x^d) < d] \to 0$ by (e) and a
Chernoff bound. Hence the value of the list is at least $(1 - s/2) + 1 - s - o(1)$.

\paragraph{Conclusion.} The split list accepts on the spot, so its value is the same in variants R and U. $\OPT$ is at least the
value of this list, so every policy in the class obtains at most $(1 + o(1))/(2 - 3s/2 - o(1))$ of $\OPT$, which is below $1/2 +
\varepsilon$ for $s$ small and $n$ large. With a cost $c$ per box the values change by at most $c$ times the expected number of
opened boxes, at most $c\,L(n + N_B)$, which is $o(1)$ for $c = L(n)^{-2}$. $\square$

\subsection{Proof of Proposition~\ref{prop:halfgap}}
\label{app:halfgap}

Write $E = E_N$, $p = 1/E^2$ and $H = E$, so that $pHE = 1$ and $H \ge 1$.

\emph{The bound.} $W^*(t)$ is the largest value of an opener (Lemma~\ref{lem:upper}), so every fixed list gives a lower bound.
For $1 \le t \le H$, listing the long shots gives $W^*(t) \ge p(H - t)E$, so $t + W^*(t) \ge t(1 - 1/E) + 1 \ge 2 - 1/E$. For $t >
H$, $t + W^*(t) > H = E \ge 2 - 2/E$, since $E^2 - 2E + 2 > 0$. For $0 \le t < 1$, the list ``sure box, then the long shots''
gives $W^*(t) \ge (1 - t) + p(H - t)(\E[\tau_{N+1}] - 1)$, so $t + W^*(t) \ge 1 + p(H - 1)(E - 1) = 1 + (1 - 1/E)^2 \ge 2 - 2/E$.

\emph{The optimum in variant U.} A long shot that succeeds is worth $H$, the largest possible reward, so halting at once is then
optimal, and failed long shots are worthless. So the state at the start of a round is the number $m$ of long shots that are
present and unopened, together with the state of the sure box: unopened and present, opened and present (held), or gone. Let
$U_1(m)$, $U_h(m)$ and $U_0(m)$ be the optimal values in these states, and put $\eta = pH/(1 - x) = 1/((1 - x)E)$. We show
$U_0(m) \le 1$, $U_h(m) \le 1 + \eta$ and $U_1(m) \le 1 + \eta$ for $m \le N$, by induction on $m$, proving the three bounds in
this order at each $m$.
(i) The utility from state $(\text{gone}, m)$ is at most $H$ times the number of successful long shots opened. The decision to
open a long shot does not depend on its reward, so the expected number of successes is $p$ times the expected number of long
shots opened. The policy may react to the disappearance of opened boxes, but that randomness is independent of the removal of
unopened boxes and can be put into the extra random element of an opener, as in the proof of Lemma~\ref{lem:upper}; so the
expected number of long shots opened is at most $\E[\tau_m] \le E$. Hence $U_0(m) \le pHE = 1$.
(ii) $U_h(0) = 1$. In the held state the searcher halts (value $1$) or opens a long shot, which succeeds with probability $p$
(value $H$); after a failure it may halt with the held box (value $1$) or continue, and then the held box is present in the next
round with probability $x$ and the other long shots thin to $m' \sim \mathrm{Bin}(m - 1, x)$. By (i) and induction,
$U_h(m) \le \max\{1,\, pH + (1 - p) \max(1, x(1 + \eta) + (1 - x))\} \le 1 + pH + x\eta = 1 + \eta$.
(iii) From $(\text{unopened}, m)$, opening the sure box and continuing leads to $U_h(m')$ or $U_0(m')$ with $m' \le m$, worth at
most $x(1 + \eta) + (1 - x) \le 1 + \eta$ by (i) and (ii) at $m$; halting after it gives $1$; opening a long shot gives at most
$pH + (1 - p)(x(1 + \eta) + (1 - x)) \le 1 + \eta$ by induction.
So $\OPT = U_1(N) \le 1 + 1/((1 - x)E)$. Finally, Lemma~\ref{lem:countingid} gives $\E[x^{-C_k}] = 1 + \beta(k - 1)$, so
$d_k \ge 1/(1 + \beta(k - 1))$ by Jensen's inequality and $E_N \ge \ln(1 + \beta N)/\beta \to \infty$. A policy that never recalls
is a policy of variant U, so its optimum is at most $\OPT$. In variant R, opening the sure box first and then the long shots as a
list gives $1 + (H - 1)\Prob[\text{some success}]$, and by Remark~\ref{rem:step2} $\Prob[\text{no success}] \le \exp(-p(\E[\tau_{N+1}]
- 1))$, which yields at least $2 - 5/(2E)$. $\square$

\subsection{Proofs for Section~\ref{sec:decay}}
\label{app:decay}

We use $Y_i$ and the two identities stated at the start of Appendix~\ref{app:upper}; here $I_i$ indicates that box $i$ is
started.

\paragraph{Independence of opening and reward.} The proof only needs the following condition, implied by the independence of
$\omega$ and the rewards: everything the searcher observes before starting box $i$ is a function of its own coins $U$, of a
random element $\xi$ independent of $(V_1,\dots,V_n)$, of its past actions, and of rewards of boxes that already finished.
Under this condition, running the strategy with $V_i$ replaced by $0$ produces the same actions up to the moment box $i$ is
started, so $I_i$ is a function of $(U, \xi, V_{-i})$ and is independent of $V_i$ and of every function of $V_i$. A box that was
started but has not finished at halting is worth $0$.

\begin{proof}[Proof of Proposition~\ref{prop:decay}]
\emph{Upper bound.} Fix a strategy and a realization, and let $S$ be the set of started boxes. By \eqref{eq:A} every finished
box is worth at most its reward, and unfinished boxes are worth $0$, so the utility is at most $\max_{i\in S} V_i - \sum_{i\in S}
c_i$. Let $\chi_i = 1$ for the smallest index attaining $\max_{i\in S}V_i$ and $\chi_j = 0$ otherwise. Then $\chi_i \le I_i$, $\sum_i \chi_i
\le 1$ and $u \le \sum_i (\chi_iV_i - I_ic_i)$. By the two identities,
\[
\E[\chi_iV_i - I_ic_i] = \E[\chi_iY_i] + \E[(\chi_i - I_i)(V_i - r_i)^+] \le \E[\chi_iY_i],
\]
so $\E[u] \le \E[\sum_i \chi_iY_i] \le \E[\sum_i \chi_i Y_i^+] \le \E[\max_i Y_i^+]$.

\emph{Lower bound.} Let $\theta_i \ge 0$ be the thresholds and call $i$ eligible if $r_i > \theta_i$. Let $i^*$ be the first box
in the order with $Y_i > \theta_i$; note that $Y_i > \theta_i$ if and only if $r_i > \theta_i$ and $V_i > \theta_i$. Every box before
$i^*$ is either skipped or has $V \le \theta$, so $\pfix$ halts exactly at $i^*$, at the end of the round in which $i^*$
finishes, and never earlier. Let $\chi^*_i = \mathbf{1}[i = i^*] \le I_i$. Since $i^*$ finishes in the halting round, \eqref{eq:A}
gives it value $V_{i^*}$, and otherwise the collected value is at least $0$. So $u(\pfix) \ge \sum_i (\chi^*_iV_i - I_ic_i)$ and
\[
\E[\chi^*_iV_i - I_ic_i] = \E[\chi^*_iY_i] + \E[(\chi^*_i - I_i)(V_i - r_i)^+].
\]
The last term vanishes pointwise: if $I_i = 1$ and $V_i > r_i$ then $V_i > r_i > \theta_i$ and $Y_i = r_i > \theta_i$, and all
earlier boxes have $Y \le \theta$, so $i = i^*$ and $\chi^*_i = 1$. Hence $\E[u(\pfix)] \ge \E[Y_{i^*}] = \mathcal Y(\sigma, \theta)$, using
that $Y_{i^*} > \theta_{i^*} \ge 0$ and that $Y_i > \theta_i$ if and only if $Y_i^+ > \theta_i$ for $\theta_i \ge 0$.

\emph{The constant.} In the free order prophet problem on independent $Y_1^+,\dots,Y_n^+$, a randomized algorithm is a mixture
of deterministic ones. By dynamic programming, the optimal value on a set $S$ of unseen variables satisfies $\mathcal V(\emptyset) = 0$ and
$\mathcal V(S) = \max_{i\in S}\E[\max(Y_i^+, \mathcal V(S\setminus\{i\}))]$. The next choice depends only on the remaining set,
and that set is fixed until it stops, so the optimal algorithm is a fixed order with thresholds: it accepts a variable if it
exceeds $\mathcal V \ge 0$ of the set after it. Its value is $\mathcal Y(\sigma, \theta)$ for that order and the backward
induction thresholds, so it is at least the value of the algorithm of \citet{BubnaChiplunkar2023}, which
obtains $0.7258\,\E[\max_i Y_i^+]$. With the lower bound, $\E[u(\pfix^{\mathrm{opt}})] \ge 0.7258\,\E[\max_i Y_i^+] \ge 0.7258\,\OPT^\omega$ by the two
bounds.
\end{proof}

\begin{proposition}\label{prop:decay-ce}
(a) If the searcher can observe, before opening, a signal correlated with an unopened reward, the ratio $\OPT/\E[u(\pfix)]$
can be arbitrarily large. (b) If $v_i(z, f, f, \omega) < z$ is allowed, $\pfix$ can have negative expected utility while
$\OPT > 0$.
\end{proposition}

\begin{proof}[Proof of Proposition~\ref{prop:decay-ce}]
(a) One box, $V = 10$ with probability $1/2$ and $0$ otherwise, cost $c = 5(1-d)$ with $d \in (0,1)$. Then $r = 10d$,
$Y \in \{0, 10d\}$ and $\E[\max Y^+] = 5d$, which is also the optimum without a signal. If the searcher sees, before opening,
a signal equal to $1$ exactly when $V = 10$, it opens only then and obtains $\frac12(10 - c) = 2.5(1+d)$. The ratio
$(1+d)/(2d)$ is unbounded as $d \to 0$.
(b) One box, $V = 1$, cost $1/2$, no processing time, so $r = 1/2$. Let the box be worth $0$ if it finishes in an odd round
and $1$ otherwise (rivals active in odd rounds). For every threshold in $[0, 1/2)$, $\pfix$ starts the box in round $1$ and
obtains $-1/2$. Idling one round and starting in round $2$ obtains $1/2$, which is optimal.
\end{proof}

\section{Supplementary results}
\label{app:beyond}

The main results do not depend on any result in this appendix.

\subsection{Ignoring competition}
\label{app:unaware}

Rules computed as if $q = 0$ can be arbitrarily bad.

\begin{proposition}[Ignoring competition]\label{prop:unaware}
Let $\pfix^{\mathrm{opt}}$ be $\pfix$ with the best free order and backward induction thresholds, computed as if $q = 0$, and let
Weitzman's rule be computed as if $q = 0$; both skip boxes that are gone.
(a) For $\varepsilon \in (0,1)$ and $M > 1$, two boxes with $V_1 \in \{0, M\}$, $\Prob[V_1 = M] = \varepsilon/M$, $V_2 = 1$, and
zero costs give $\E[u(\pfix^{\mathrm{opt}})] = \varepsilon + (1-q)(1 - \varepsilon/M)$ and $\OPT \ge 1$.
(b) For $N \ge 2$, box $1$ with $V_1 \in \{1, N\}$, $\Prob[V_1 = N] = 1/N$, cost $1 - 1/N$, and box $2$ with $V_2 \in \{0, N\}$,
$\Prob[V_2 = N] = 1/N$, cost $1 - 1/N - 1/N^2$, give $\E[u(\mathrm{Weitzman})] = 1/N + 1/N^2 + (1-q)(1 - 1/N)$ and $\OPT \ge 1$.
So the ratio in (a) is at least $1/(\varepsilon + 1 - q)$, and at $q = 1$ the ratios are at least $1/\varepsilon$ and $N^2/(N+1)$.
\end{proposition}

Family (b) adapts a deadline example of \citet{QinEtAl2026}; that Weitzman's rule can be arbitrarily bad under random removal was
shown earlier by \citet[Example 1]{BrownUru2023SSRN} with normal distributions.

\begin{proof}
(a) Both costs are $0$, so $r_1 = M$, $r_2 = 1$, $Y_1 = V_1$ and $Y_2 = 1$. In the free order prophet problem the order $(1,2)$
with thresholds $(1, 0)$ is worth $\varepsilon + 1 - \varepsilon/M$, and the order $(2,1)$ is worth $1$ (box $2$ is accepted
against the threshold $\E[Y_1] = \varepsilon < 1$). Since $M > 1$ the first order is strictly better. In round $1$, $\pfix$ opens
box $1$; with probability $\varepsilon/M$ it sees $M > 1$ and halts with $M$. Otherwise it continues, box $2$ survives the end of
round $1$ with probability $1 - q$ and is then opened and kept (value $1$); if box $2$ is gone the strategy halts with $0$. So
$\E[u] = \varepsilon + (1-q)(1-\varepsilon/M)$, while opening box $2$ in round $1$ gives $\OPT \ge 1$.
(b) For box $1$, $\E[(V_1 - r)^+] = (N - r)/N$ for $1 \le r < N$, so $r_1 = 1$; for box $2$ the same formula on $[0, N)$ and
$c_2 = 1 - 1/N - 1/N^2$ give $r_2 = 1 + 1/N$, which lies in $[0, N)$ and makes $c_2 \ge 0$ because $N \ge 2$. Also $\E[V_1] -
c_1 = 1$. Weitzman's rule opens box $2$ in round $1$. If $V_2 = N$ (probability $1/N$) it halts, since $N \ge r_1$. If $V_2 = 0$ it
continues; box $1$ survives with probability $1-q$ and is then opened, with expected net gain $1$. So $\E[u] = -c_2 + 1 + (1-q)(1 -
1/N) = 1/N + 1/N^2 + (1-q)(1-1/N)$, while opening box $1$ and halting gives $\OPT \ge 1$.
\end{proof}

\subsection{A weaker sufficient condition}
\label{app:prefix}

In this subsection and the next we use the setting of \citet{BrownUru2024}: free acquisition and survival probability $x = 1 - q$
per exploration, with $v^*$ a minimizer of $t + W^*(t)$ (in computations, the midpoint when the minimizers form an interval). A
box is dominant if $r_i \ge v^*$; let $N_D$ be the number of dominant boxes. Their policies go through the dominant boxes in a
fixed order, accept a reward above $v^*$ (a reward equal to $v^*$ with some probability) and stop at the first acceptance. For a
dominant box let $\nu_i = \E[(V_i - v^*)^+] - c_i$. Complementary slackness in their dual \citep[Proposition 7]{BrownUru2023SSRN}, which
assumes no ties, extends to all instances (Lemma~\ref{lem:budgets}): there are acceptance probabilities $\alpha_i$, between $\Prob[V_i >
v^*]$ and $\Prob[V_i \ge v^*]$ and equal to $\Prob[V_i \ge v^*]$ when $\nu_i = 0$, and budgets $n_i \ge 0$ with $\sum_i n_i \nu_i =
W^*(v^*)$ and $\sum_i n_i \alpha_i = 1$ ($\le 1$ if $v^* = 0$). So $V^{\lambda^*} = v^* + \sum_i n_i \nu_i$. Every $\alpha_i$ is positive, and
we write $a_i = \nu_i/\alpha_i$; box $i$, when opened, yields $\alpha_i(v^* + a_i)$ in expectation, net of its cost. Their order $\sigma_v$
sorts the dominant boxes by decreasing $a_i$.

\begin{proposition}[A weaker sufficient condition]\label{prop:prefix}
List the dominant boxes in the order $\sigma_v$ and let $m_k = \alpha_{\sigma_v(k)}\, d_k$ and $\rho_k = \alpha_{\sigma_v(k)}\, n_{\sigma_v(k)}$.
If $m_1 + \dots + m_k \ge \rho_1 + \dots + \rho_k$ for every $k$, then their policy with $\sigma_v$ and the acceptance
probabilities $\alpha_i$ obtains at least $(1 - (1 - 1/N_D)^{N_D})\, V^{\lambda^*} \ge (1 - 1/e)\OPT$.
\end{proposition}

Under their condition (a) the two sides are equal in every prefix except possibly the last.

\begin{proof}
Write $e_k$ for the probability that the policy has not stopped before the $k$-th box of $\sigma_v$. The value is $\sum_k (v^* +
a_k)(e_k - e_{k+1})$ with $a_k = a_{\sigma_v(k)}$, which by Abel summation equals $v^*(1 - e_{N_D+1}) + \sum_k (a_k - a_{k+1})(1 -
e_{k+1})$ with nonnegative coefficients, while $V^{\lambda^*} = v^* + \sum_k (a_k - a_{k+1}) R_k$ with $R_k = \rho_1 + \dots +
\rho_k \le 1$. By Remark~\ref{rem:step2}, $1 - e_{k+1} \ge 1 - \prod_{j \le k}(1 - m_j) \ge 1 - (1 - \bar m_k/k)^k$ with $\bar m_k = m_1 + \dots
+ m_k$. Since $y \mapsto 1 - (1 - y/k)^k$ is nondecreasing on $[0, k]$ and $\bar m_k \ge R_k$, and $y \mapsto (1 - (1 - y/k)^k)/y$ is
nonincreasing with $R_k \le 1$, we get $1 - e_{k+1} \ge (1 - (1 - 1/k)^k) R_k \ge (1 - (1 - 1/N_D)^{N_D}) R_k$, using $k \le N_D$.
The same bound at $k = N_D$ handles the term $v^*(1 - e_{N_D + 1})$, since $v^* > 0$ forces $R_{N_D} = 1$.
\end{proof}

The condition is checkable in polynomial time. On the instances of Figure~\ref{fig:ratio}, with the budgets of
Lemma~\ref{lem:budgets}, it holds on $1{,}880$ of the $2{,}100$ pairs with $q > 0$, against $1{,}842$ for condition (a), and on all
of them $\sigma_v$ met the bound in an exact computation.

Throughout the rest of this subsection, $x \in (0,1)$ (at $x = 1$ all $d_k = 1$ and every order below gives the same quantities),
$d_k = \E[x^{C_k}]$, and $J_k \in \{0,1\}$ indicates that the $k$-th box of a list is opened in the no-stop run, so that
$\Prob[J_k = 1 \mid J_1, \dots, J_{k-1}] = x^{C_k}$ with $C_k = J_1 + \dots + J_{k-1}$. Rewards are independent of $(J_k)_k$ because
removal ignores rewards. The $d_k$ decrease strictly, since $d_k - d_{k+1} = \E[x^{C_k}(1 - x^{J_k})] > 0$. For a dominant box let $\ell_i = \Prob[V_i >
v^*]$ if $r_i > v^*$ and $\ell_i = 0$ if $r_i = v^*$, and $u_i = \Prob[V_i \ge v^*]$. These are minus the right and left
derivatives of $w_i$ at $v^*$. For an order $\sigma$ of the dominant boxes write $F_\sigma = \sum_k d_k \ell_{\sigma(k)}$ and $\bar
F_\sigma = \sum_k d_k u_{\sigma(k)}$, and let $\mathcal G$ be the set of orders that sort the dominant boxes by decreasing $w_i(v^*)
= \nu_i$.

\begin{lemma}\label{lem:budgets}
There are orders $\sigma, \sigma' \in \mathcal G$, equal or differing by one swap of two adjacent boxes with equal $\nu_i > 0$,
and a weight $\Phi \in [0,1]$ such that the budgets $z_i = \Phi d_{\sigma^{-1}(i)} + (1 - \Phi) d_{\sigma'^{-1}(i)}$ satisfy
$\sum_i z_i \ell_i \le 1 \le \sum_i z_i u_i$ (only the first inequality if $v^* = 0$). Consequently there are acceptance
probabilities $\alpha_i \in [\ell_i, u_i]$, with $\alpha_i = u_i$ when $\nu_i = 0$, and budgets $n_i$, equal to $z_i$ when $\nu_i > 0$ and in
$[0, z_i]$ when $\nu_i = 0$, with $\sum_i n_i \alpha_i = 1$ ($\le 1$ if $v^* = 0$) and $\sum_i n_i \nu_i = W^*(v^*)$.
\end{lemma}

\begin{proof}
$W^*(t) = \max_\sigma \sum_k d_k w_{\sigma(k)}(t)$ is a maximum of finitely many convex functions, and since the $d_k$ decrease
strictly the maximizers at $v^*$ are exactly the orders in $\mathcal G$ (boxes that are not dominant have $w_i = 0$ near $v^*$;
we place them last). The one-sided derivatives of a maximum of finitely many convex functions are the extreme one-sided
derivatives over the maximizers, so optimality of $v^*$ for $t + W^*(t)$ gives $1 - \min_{\sigma \in \mathcal G} F_\sigma \ge 0$
and, if $v^* > 0$, $1 - \max_{\sigma \in \mathcal G} \bar F_\sigma \le 0$. By the rearrangement inequality the minimum of $F$ is
attained by $\sigma^+$, which sorts each group of equal $\nu_i$ by increasing $\ell_i$, and the maximum of $\bar F$ by $\sigma^-$,
which sorts each group by decreasing $u_i$. In the group with $\nu_i = 0$ all $\ell_i$ are $0$, so we give it the order of
$\sigma^-$ in $\sigma^+$ as well. Walk from $\sigma^+$ to $\sigma^-$ by swaps of adjacent boxes inside groups, $\sigma^0 = \sigma^+,
\dots, \sigma^m = \sigma^-$, all in $\mathcal G$. If no $\sigma^l$ has $\bar F_{\sigma^l} \ge 1$ (possible only when $v^* = 0$), take
$\sigma = \sigma' = \sigma^0$. Otherwise let $l$ be the first index with $\bar F_{\sigma^l} \ge 1$. If $l = 0$ or $F_{\sigma^l} \le 1$,
take $\sigma = \sigma' = \sigma^l$. Otherwise $F_{\sigma^{l-1}} \le \bar F_{\sigma^{l-1}} < 1 < F_{\sigma^l}$; take $\sigma =
\sigma^l$, $\sigma' = \sigma^{l-1}$ and $\Phi = (1 - F_{\sigma^{l-1}})/(F_{\sigma^l} - F_{\sigma^{l-1}})$, so that $\sum_i z_i
\ell_i = 1 \le \sum_i z_i u_i$.

For the second part, if $\sum_{\nu_i > 0} z_i u_i \ge 1$, set $\alpha_i = \ell_i + \Psi(u_i - \ell_i)$ for the boxes with
$\nu_i > 0$ with the $\Psi \in [0,1]$ that gives $\sum_{\nu_i > 0} z_i \alpha_i = 1$, and $n_i = 0$ when $\nu_i = 0$. If this sum is below $1$, set
$\alpha_i = u_i$ for all boxes and give the boxes with $\nu_i = 0$ budgets $n_i \in [0, z_i]$ that raise $\sum_i n_i \alpha_i$ to $1$, which
is possible because $\sum_i z_i u_i \ge 1$ (if $v^* > 0$). Both orders are in $\mathcal G$, so $\sum_i z_i \nu_i = W^*(v^*)$, and
lowering budgets of boxes with $\nu_i = 0$ does not change this sum.
\end{proof}

For a box with $\nu_i > 0$ the probability $\alpha_i$ accepts rewards above $v^*$ and a reward equal to $v^*$ with probability $\Psi$;
for a box with $\nu_i = 0$ we have $r_i = v^*$, and accepting every $V_i \ge v^*$ gives $\E[V_i \mathbf 1\{V_i \ge r_i\}] - c_i =
r_i \Prob[V_i \ge r_i]$, that is, $a_i = 0$. With these $\alpha_i$ and $n_i$ the proof of Proposition~\ref{prop:prefix} goes through as
written, because it uses only $n \ge 0$, $\sum_i n_i \alpha_i = 1$ (or $\le 1$ with $v^* = 0$) and $V^{\lambda^*} = v^* + \sum_i n_i
\nu_i$.

\subsection{Free inspection}
\label{app:free}

\begin{proposition}[Free inspection]\label{prop:free}
In the removal model, variant R, with $c_i = 0$ for all boxes, the following policy obtains at least $(1 - 1/e)\, V^{\lambda^*} \ge
(1 - 1/e)\OPT$: open every dominant box in the order, or the random mixture of two orders, given by Lemma~\ref{lem:budgets}, and
keep the best reward. Both orders sort the dominant boxes by decreasing $\nu_i$, and they differ by one swap of two adjacent tied
boxes.
\end{proposition}

The tie rule matters. With a sure reward $1$, a reward $1$ with probability $0.01$, and $x = 0.1$, both boxes have $\nu_i = 0$ and
opening the long shot first obtains $0.109\, V^{\lambda^*}$; when two surplus curves cross at $v^*$, a fair coin between the two
orders can fall below $(1 - 1/e)V^{\lambda^*}$. On $2{,}206$ instances with ties at $v^*$ (supports in $\{0, \dots, 4\}$, $n \le 5$)
the worst ratio of this policy to $V^{\lambda^*}$ was $0.767$, while the worst arbitrary order among the tied boxes fell to $0.086$.
With inspection costs this policy wastes costs, and the natural repair, which opens a box only if its reservation
value exceeds the best reward held, fell to $0.62\, V^{\lambda^*}$ in our searches: the order that saves costs (by
reservation value) and the order that saves availability (by surplus) conflict.

\begin{proof}
Here $c_i = 0$, so $w_i(t) = \E[(V_i - t)^+]$ and $\ell_i = \Prob[V_i > v^*]$ for every dominant box. Let $\sigma, \sigma', \Phi$
and $z$ be as in Lemma~\ref{lem:budgets}, and let the policy use $\sigma$ with probability $\Phi$ and $\sigma'$ otherwise, opening
every dominant box when its turn comes and keeping the best reward $\bar V$. It never stops early, so for a fixed order it is the no-stop
run. With $\varphi_k(s) = \Prob[V_{\sigma(k)} > s]$, independence and Remark~\ref{rem:step2} give $\Prob[\bar V \le s \mid \sigma] =
\E[\prod_k (1 - \varphi_k(s))^{J_k}] \le \prod_k (1 - d_k \varphi_k(s))$. If $\sigma' = \sigma$, this product is $\prod_i (1 - z_i
\Prob[V_i > s])$. Otherwise $\sigma$ and $\sigma'$ differ only in the boxes $i, j$ at positions $k, k+1$, and the two products share
the factors $\Gamma$ of the other boxes, so with $\varphi_i = \Prob[V_i > s]$ the mixture of the two upper bounds is
\[
\Gamma\,\big[1 - z_i \varphi_i - z_j \varphi_j + d_k d_{k+1} \varphi_i \varphi_j\big] \le \Gamma\,(1 - z_i \varphi_i)(1 - z_j \varphi_j),
\]
because $z_i + z_j = d_k + d_{k+1}$ with $z_i, z_j \in [d_{k+1}, d_k]$ gives $z_i z_j \ge d_k d_{k+1}$. In both cases $\Prob[\bar V \le
s] \le \prod_i (1 - z_i \Prob[V_i > s]) \le e^{-F_z(s)}$ with $F_z(s) = \sum_i z_i \Prob[V_i > s]$, for every $s$. Since $1 - e^{-y}
\ge (1 - 1/e)\min(1, y)$ for $y \ge 0$, and with $h_z(t) = t + \sum_i z_i w_i(t)$,
\[
\E[\bar V] = \int_0^\infty \Prob[\bar V > s]\, ds \;\ge\; (1 - 1/e) \int_0^\infty \min(1, F_z(s))\, ds = (1 - 1/e) \min_{t \ge 0} h_z(t).
\]
The equality holds because $F_z$ is nonincreasing: for every $t$, $\int_0^t \min(1, F_z) \le t$ and $\int_t^\infty \min(1, F_z) \le
\int_t^\infty F_z = \sum_i z_i w_i(t)$, with equality where $F_z$ crosses $1$. The function $h_z$ is convex with right derivative
$1 - \sum_i z_i \ell_i \ge 0$ at $v^*$ and, if $v^* > 0$, left derivative $1 - \sum_i z_i u_i \le 0$ there. So $v^*$ minimizes
$h_z$, and $\min_t h_z = v^* + \sum_i z_i \nu_i = v^* + W^*(v^*) = V^{\lambda^*}$. Finally $V^{\lambda^*} \ge \OPT$ in variant R by
Lemma~\ref{lem:upper} and Remark~\ref{rem:dual}.
\end{proof}

\subsection{A time-indexed program}
\label{app:timelp}

\begin{lemma}[A time-indexed benchmark]\label{lem:timelp}
Let $x \in (0, 1]$. For any policy that accepts or discards each reward when it sees it, let $y_{i,k}$ be the probability that box
$i$ is the $k$-th box opened and $a_{i,k}$ the probability that it is then accepted ($k = 1, \dots, n$). Then $\sum_k y_{i,k}\,
x^{-(k-1)} \le 1$ for every box $i$, $\sum_i y_{i,1} \le 1$, $\sum_i y_{i,k+1} \le \sum_i (y_{i,k} - a_{i,k})$, and $\sum_{i \in
S}\sum_k y_{i,k} \le \E[\tau_{|S|}]$ for every set $S$ (the polymatroid constraints).
\end{lemma}

\begin{proof}
The first inequality follows from optional stopping. Fix box $i$, let $P_k$ indicate that $i$ is present and unopened at the start
of step $k$, and let $T_i$ be the step at which $i$ is opened ($T_i = \infty$ if never). Put $Q_k = x^{-(k-1)} P_k + \sum_{j < k}
x^{-(j-1)}\mathbf 1\{T_i = j\}$, and freeze $Q$ once the policy halts. If $i$ is not opened at step $k$, it survives to step $k+1$
with probability $x$, independently of everything the policy has seen; if it is opened, $P_k = 1$. So $\E[Q_{k+1} \mid \text{history
up to the decision at } k] = Q_k$, and $Q_1 = 1$. Hence $\sum_{k \le n} x^{-(k-1)} \Prob[T_i = k] \le \E[Q_{n+1}] = 1$. If a policy
could let rounds pass without opening, its $k$-th opening would happen at a round $R \ge k$, and $x^{-(k-1)} \le x^{-(R-1)}$, so the
constraint still holds. The second and third say that one box is opened per step and that the policy continues only after a
rejection; the last follows from the proof of \citet[Proposition 3]{BrownUru2023SSRN}.
\end{proof}

For two-point rewards write $\Delta_i = p_i h_i - c_i$ and, when $c_i \le p_i h_i$, $r_i = h_i - c_i/p_i$. Maximizing $\sum_{i,k} (h_i a_{i,k} - c_i
y_{i,k})$ over $k = 1, \dots, n$ subject to these constraints and $a_{i,k} \le p_i y_{i,k}$ gives a linear program whose value is an
upper bound on every such policy and at most $V^{\lambda^*}$. Indeed, summing the flow constraints gives $\sum_{i,k} a_{i,k} \le 1$,
so for every $t \ge 0$ the objective is at most $t + \sum_{i,k}((h_i - t)a_{i,k} - c_i y_{i,k}) \le t + \sum_i Z_i\, w_i(t)$, with
$Z_i = \sum_k y_{i,k}$, because $a_{i,k} \le p_i y_{i,k}$ and $p_i(h_i - t)^+ - c_i \le w_i(t)$ for two-point rewards; by the
polymatroid constraints and the greedy algorithm this is at most $t + W^*(t)$. We computed the program only for two-point rewards.
On the instances of Proposition~\ref{prop:halfgap} the best policy that accepts or discards on the spot obtains at least $0.84$
times its value ($N \le 11$, $x \in \{0.5, 0.8\}$), while it obtains between $0.67$ and $0.73$ of $V^{\lambda^*}$. Since
the program is at most $V^{\lambda^*}$, Theorem~\ref{thm:main} also gives $\ALG(t^*)$ at least half of it. The program bounds only
policies that decide on the spot; in variant R a policy that keeps the sure box can obtain more than the program on these
instances. On small instances the greedy order with the best single threshold never fell below $0.70$ of the program.
The horizon $n$ matters, as the next subsection shows.

\subsection{Empty boxes}
\label{app:fillers}

\begin{lemma}[Empty boxes]\label{lem:fillers}
Let rewards be two-point and $x = 1$. Let $z$ be an optimal solution of the ex ante bound $\max\{\sum_i \Delta_i z_i : 0 \le z \le
1, \sum_i p_i z_i \le 1\}$ with $\sum_i p_i z_i = 1$, and let $S = \sum_i z_i$. With $K$ boxes in total, the program of
Lemma~\ref{lem:timelp} is at least $(1 - (1 - 1/S)^K)$ times the ex ante bound, and at most the ex ante bound.
\end{lemma}

\begin{proof}
Since $p_i \le 1$, $S \ge 1$. Put $\mu_1 = 1$, $\mu_{k+1} = \mu_k(1 - 1/S)$, $y_{i,k} = \mu_k z_i / S$ and $a_{i,k} = p_i y_{i,k}$
for $k \le K$. Then one box is opened at step $1$, the flow constraints hold with equality because $\sum_i (1 - p_i) z_i = S - 1$,
$\sum_k y_{i,k} = z_i(1 - (1 - 1/S)^K) \le 1$, and the polymatroid constraints hold since $\E[\tau_s] = s$ without removal; the
value is $(1 - (1 - 1/S)^K)\sum_i \Delta_i z_i$. For the upper bound put $z'_i = \sum_k a_{i,k}/p_i \le \sum_k y_{i,k} \le 1$ (the
last by the presence constraint at $x = 1$). Since costs are nonnegative, the objective is at most $\sum_i (p_i h_i - c_i) z'_i$,
and $\sum_i p_i z'_i = \sum_{i,k} a_{i,k} \le 1$, so $z'$ is feasible for the ex ante bound.
\end{proof}

So adding empty boxes ($V_i = 0$, $c_i = 0$), which changes neither the optimum nor any threshold policy, makes the program equal to
the ex ante bound: the program lets the search reopen a box on average, and the number of boxes enters only as its horizon. Against
the ex ante bound the best threshold policy can fall below $1 - 1/e$: a $28$-box instance gives $0.63199$, and with $60$ added empty
boxes the exact program gives $0.63199$ as well.

\subsection{Single-threshold rules can fall below \texorpdfstring{$1 - 1/e$}{1 - 1/e}}
\label{app:btfail}

\begin{proposition}[Exact computation]\label{prop:btfail}
There is an instance without removal ($q = 0$) on which the greedy order with the best single threshold obtains $0.62948$ of the
optimum, which is below $1 - 1/e$. It has twelve groups of identical two-point boxes, about $1.1 \times 10^7$ boxes in total
(Appendix~\ref{app:instances}).
\end{proposition}

For two-point boxes $w_i(t) = p_i(r_i - t)^+$, so this family is our rule $\ALG(t)$ with the best $t$. Without removal Weitzman's
rule opens boxes by reservation value and stops at the first positive reward, because $h_i \ge r_i$ is at least every later
reservation value \citep[p.~648, first example]{Weitzman1979}; so it never uses recall, and the optimum is the value of the
reservation-value order. Copies of a group are adjacent in every list involved, so values are exact closed forms: a list of
groups with $N_k$ copies of $(r_k, p_k)$ is worth $\sum_k r_k (1 - (1 - p_k)^{N_k}) \prod_{l < k} (1 - p_l)^{N_l}$. The greedy
order by $p_i(r_i - t)$ lets a group with a high acceptance probability and a slightly lower value move ahead at every threshold,
and with many such groups no single threshold sends them all behind the long shots. In a limit of many small boxes the ratio falls
further ($0.624$ with twelve groups); it is at least $1/2$ by Theorem~\ref{thm:main}. The failure needs extreme instances: with at
most $60$ copies per group and acceptance probabilities at least $0.001$ the worst ratio we found was $0.735$. Taking the
better of this policy and the reservation-value order, each with its best threshold, is optimal without removal, since the
reservation-value order with threshold $0$ is Weitzman's rule.

\subsection{Virtual time and a slot bound}
\label{app:virtual}

In the no-stop run of a list let $T_k = x^{-C_k}$ as in
Section~\ref{sec:limits}.

\begin{lemma}[Virtual time]\label{lem:virtual}
(a) Given the past, the $k$-th box is present at its turn with probability exactly $1/T_k$, and $\E[T_{k+1} \mid \text{past}] = T_k
+ \beta$; so $\E[T_{n+1}] = 1 + n\beta$ for every list.
(b) $\operatorname{Var}(T_{n+1}) = \beta^3 n(n-1)/2$.
(c) $1/(1 + \beta n) \le \E[x^{C_{n+1}}] \le 1/(1 + (1 - x)n)$.
(d) For two-point boxes, let $\Pi_k = \prod_{j<k}(1 - p_j)^{J_j}$, where $J_j$ indicates that the $j$-th box is opened in the no-stop
run, and $F_k = \E[\Pi_k / T_k]$. The list run by opening the first present box and stopping at the first positive reward has value
$\sum_k \Delta_k F_k$, and $F_{k+1} = F_k - \gamma_k\, \E[\Pi_k / T_k^2]$ with $\gamma_k = 1 - x + x p_k$.
\end{lemma}

By (b) the relative variance of $T_{n+1}$ tends to $\beta/2$: virtual time does not concentrate for a fixed removal rate, only as $x
\to 1$. In (d), a box uses up the weight of its slot at rate $\gamma/T$.

\begin{proposition}[Slot bound]\label{prop:slot}
For every list of two-point boxes with $\Delta_k \ge 0$ for every $k$, run as in Lemma~\ref{lem:virtual}(d), the value is at most
$\sum_k \Delta_k f_k$, where $f_1 = 1$ and $f_{k+1} = f_k\big(1 - \gamma_k/(1 + \beta(k-1))\big)$.
\end{proposition}

The bound is deterministic and cheap to maximize over lists, and $F_k \le f_k$ holds for every list; the condition $\Delta_k \ge 0$
is needed only in the last step, and the bound fails without it. In our computations, the list that maximizes the bound obtained at
least $0.997$ of the best policy that accepts or discards on the spot on $400$ random instances with at most six boxes, and as little
as $0.939$ on two-group instances found by search. The maximum of the bound over lists is not an upper bound on that optimum, which
adapts to the boxes still present: on one two-group instance it was $0.953$ of the optimum.

\begin{proof}[Proof of Lemma~\ref{lem:virtual}]
(a) Given the past, the $k$-th box has survived $C_k$ rounds, so it is present with probability $x^{C_k} = 1/T_k$; the rest is
Lemma~\ref{lem:counting}(a). (b) Given the past, $T_{k+1} = T_k/x$ with probability $1/T_k$ and $T_{k+1} = T_k$ otherwise, so
$\E[T_{k+1}^2 \mid \text{past}] = T_k^2 + (x^{-2} - 1)T_k$, and $x^{-2} - 1 = \beta(\beta + 2)$. Taking expectations and using (a),
$\E[T_{n+1}^2] = 1 + \beta(\beta + 2)\sum_{k=1}^{n}(1 + \beta(k-1)) = 1 + \beta(\beta + 2)(n + \beta n(n-1)/2)$; subtracting $(1 +
\beta n)^2$ gives the claim. (c) The lower bound is Jensen's inequality, $\E[1/T_{n+1}] \ge 1/\E[T_{n+1}]$. For the upper bound let
$d_k = \E[x^{C_k}]$, $a = 1 - x$ and $D_k = 1/(1 + a(k-1))$. Since $\E[x^{C_{k+1}} \mid C_k] = x^{C_k} - a x^{2C_k}$, we have
$d_{k+1} \le g(d_k)$ with $g(d) = d - a d^2$. Now $d_1 = D_1 = 1$ and $d_2 = x \le 1/(1 + a) = D_2$. The function $g$ is increasing
on $[0, 1/(2a)]$, which contains $[0, D_2]$ because $a \le 1$. If $d_k \le D_k \le D_2$ for some $k \ge 2$, then $d_{k+1} \le g(D_k)
= (u - a)/u^2$ with $u = 1 + a(k-1)$, and $(u - a)(u + a) \le u^2$ gives $d_{k+1} \le 1/(u + a) = D_{k+1}$. (d) Given the past, with
probability $1/T_k$ the box is opened, $\Pi$ is multiplied by $1 - p_k$ and $T$ by $1/x$; otherwise nothing changes. So
$\E[\Pi_{k+1}/T_{k+1} \mid \text{past}] = (\Pi_k/T_k)(1 - 1/T_k) + (1 - p_k)x\,\Pi_k/T_k^2 = \Pi_k/T_k - \gamma_k \Pi_k/T_k^2$. The
list that stops at the first positive reward coincides with the run that never stops until it stops, and rewards are independent of
the removal process, so box $k$ is opened with probability $\E[\Pi_k x^{C_k}] = F_k$ and contributes $\Delta_k$ in expectation.
\end{proof}

\begin{proof}[Proof of Proposition~\ref{prop:slot}]
$\Pi_k$ is the product of Lemma~\ref{lem:cov} with $s_j = 1 - p_j$, so $\E[x^{C_k}\Pi_k] \ge d_k\,\E[\Pi_k]$. If $\E[\Pi_k] > 0$, let
$\E_\Pi$ be the expectation reweighted by $\Pi_k$. Then $F_k = \E[\Pi_k]\,\E_\Pi[1/T_k]$, and Jensen's inequality gives $\E[\Pi_k/T_k^2]
= \E[\Pi_k]\,\E_\Pi[1/T_k^2] \ge \E[\Pi_k]\,(\E_\Pi[1/T_k])^2 = F_k\,\E_\Pi[1/T_k] \ge F_k\, d_k$. By Lemma~\ref{lem:virtual}(d),
$F_{k+1} \le F_k(1 - \gamma_k d_k) \le F_k(1 - \gamma_k/(1 + \beta(k-1)))$, using $d_k \ge 1/(1 + \beta(k-1))$ from (c); if
$\E[\Pi_k] = 0$ then $F_{k+1} = 0$. Since $\gamma_k \le 1 \le 1 + \beta(k-1)$, each factor lies in $[0, 1]$, and induction from $F_1
= f_1 = 1$ gives $F_k \le f_k$ for every list. With $\Delta_k \ge 0$ the value $\sum_k \Delta_k F_k$ is at most $\sum_k \Delta_k
f_k$.
\end{proof}

\paragraph{Timing of roundings.} Part (a) also controls the timing of roundings of time-indexed programs. Suppose each box $i$
independently draws a target step $k$ with probability $y_{i,k}x^{-(k-1)}$, where $\sum_i y_{i,l} \le 1$ for every step $l$ and
$\sum_k y_{i,k}x^{-(k-1)} \le 1$ for every box, and the boxes are listed by target step. Then a box with target step $k$ is present
at its turn with probability at least $x^{k-1}$ if no other box can draw step $k$, at least $x^{k-1}/(1 + \beta/2)$ if boxes that
drew the same step are put in uniformly random order, and at least $x^k$ in every case. Indeed, fix the draws of the other boxes.
The list is then fixed, and by Lemma~\ref{lem:counting}(a) the box $i$ with target step $k$ has $\E[x^{-C} \mid \text{draws}] = 1 +
\beta A_i$, where $A_i$ is the number of boxes listed ahead of it. The draws are independent, so $\E[A_i \mid i \text{ drew } k] \le
\sum_{l<k} \sum_{j \ne i} y_{j,l}x^{-(l-1)} + \Xi \sum_{j \ne i} y_{j,k}x^{-(k-1)} \le \sum_{l<k} x^{-(l-1)} + \Xi x^{-(k-1)}$,
where $\Xi$ is the expected fraction of the boxes that drew step $k$ placed ahead of $i$: $\Xi = 0$ if no other box can draw
step $k$, $\Xi = 1/2$ for a uniformly random order among them, and $\Xi \le 1$ always. Since $1 + \beta\sum_{l<k}x^{-(l-1)} =
x^{-(k-1)}$, this gives $\E[x^{-C}] \le x^{-(k-1)}(1 + \Xi\beta)$, and Jensen's inequality gives presence $\E[x^{C}] \ge
x^{k-1}/(1 + \Xi\beta)$, which is $x^k$ for $\Xi = 1$. Such roundings keep the timing of the program; what they lose is the
order of the rewards.

\section{Instances and numerical details}
\label{app:instances}

All numbers in this appendix are computed, not proved.

\subsection{Instances}

\paragraph{Proposition~\ref{prop:gap}.} Survival $x = 0.8$, ten two-point boxes (reward $h_i$ with probability $p_i$, else $0$),
each with cost $10^{-4}$:
\begin{center}
\footnotesize
\setlength{\tabcolsep}{4pt}
\begin{tabular}{lccccc}
\toprule
$h_i$ & $0.762288$ & $0.881471$ & $1.083183$ & $1.420098$ & $2.035575$ \\
$p_i$ & $0.5459881$ & $0.30029346$ & $0.1651614$ & $0.09083877$ & $0.04996132$ \\
\midrule
$h_i$ & $3.155168$ & $5.187484$ & $8.890423$ & $15.617572$ & $27.878579$ \\
$p_i$ & $0.02747873$ & $0.0151133$ & $0.00831232$ & $0.00457177$ & $0.00251448$ \\
\bottomrule
\end{tabular}
\end{center}
Then $V^{\lambda^*} = 1.0226063$ and $\OPT = 0.6459976$ in variant U
(also without recall), a ratio of $0.6317168$.

\paragraph{Proposition~\ref{prop:split} and Table~\ref{tab:mechanism}.} Group B has $N_B$ boxes worth $1$ surely. Group A has $N_A$
long shots worth $R = 1/(1 - e^{-a})$ with probability $p = a(1 - x)/\ln N_B$ (else $0$). Costs are zero. The two instances of the
proposition are $x = 0.8$, $N_B = 10^{12}$, $N_A = 5 \times 10^{14}$, $a = 10^{-5}$ ($p = 7.238 \times 10^{-8}$, $R = 100000.5$),
and $x = 0.5$, $N_B = 10^6$, $N_A = 2 \times 10^8$, $a = 10^{-3}$ ($p = 3.619 \times 10^{-5}$, $R = 1000.5$). The other rows of
Table~\ref{tab:mechanism} use $x = 0.8$, $a = 10^{-5}$, and $(N_B, N_A) = (10^6, 5 \times 10^7)$ and $(10^8, 5 \times 10^9)$.
A block-wise policy that accepts or discards on the spot can take a sure box at once (value $1$), open only the long shots, or open
the long shots and then the sure group. On the two instances these are worth $1$, $1.05104$, $1.05996$ and $1$, $0.98810$,
$0.99527$. The split list ($M$ long shots, the sure group, the remaining long shots) is worth $1.83246$ at $M = 7.77 \times 10^{11}$
and $1.61336$ at $M = 2.38 \times 10^{5}$, so the ratios are $0.5784$ and $0.6198$; for the table, $1.14172/1.78296 = 0.640$ and
$1.10169/1.80587 = 0.610$. In variant R the policy that opens the sure group without accepting, then the long shots, and keeps the
best reward is worth $1.20165$ and $1.27673$; the optimum lies in $[2.0150, 2.0439]$ and $[1.8728, 1.9517]$, where the lower end
is the split list run without stopping and keeping the best reward, and the upper end is $\min_t (t + W^*(t))$
(Lemma~\ref{lem:upper}) with $W^*$ computed exactly for the two group orders. In variant U the same policy is worth at most
$0.213$ and $0.291$: we charge $R$ for each success among the long shots, and for the held sure boxes the probability that one of
them survives the $D$ rounds spent on the long shots, which is at most $x^D/(1 - x)$.

\paragraph{Proposition~\ref{prop:btfail}.} No removal. Group $j$ has $N_j$ copies of a two-point box with reservation value $r_j$
and success probability $p_j$; any cost $c \ge 0$ with $h_j = r_j + c/p_j$ gives the same values.
\begin{center}
\footnotesize
\setlength{\tabcolsep}{4pt}
\begin{tabular}{rrrr|rrrr}
\toprule
$j$ & $r_j$ & $p_j$ & $N_j$ & $j$ & $r_j$ & $p_j$ & $N_j$ \\
\midrule
0 & 3.8457 & $2.898229063 \times 10^{-7}$ & 437854 & 6 & 0.58088 & 0.007663591479 & 44 \\
1 & 1.4851 & $3.796504485 \times 10^{-6}$ & 7806 & 7 & 0.57629 & 0.1337521152 & 5 \\
2 & 1.0995 & $1.944217797 \times 10^{-5}$ & 10832 & 8 & 0.57597 & $7.606916854 \times 10^{-7}$ & 10616522 \\
3 & 0.69884 & 0.0002733003407 & 610 & 9 & 0.56544 & 0.007275909228 & 238 \\
4 & 0.61283 & 0.001138742727 & 167 & 10 & 0.55781 & 0.3 & 31 \\
5 & 0.60339 & 0.0009923970237 & 243 & 11 & 0.55483 & 0.06977585128 & 224 \\
\bottomrule
\end{tabular}
\end{center}
The optimum (reservation-value order) is $1.094295$. The best threshold is any $t$ just below $0.57629$, the reservation value
of group 7, with group order $4, 6, 3, 5, 2, 1, 0, 7$ and value $0.688842$, a ratio of $0.62948$; at $t = 0.57629$ itself group 7
is no longer eligible and the ratio is lower.

\subsection{Finite values for Theorem~\ref{thm:static}}

With the parameters of Example~\ref{ex:instance} ($x = 0.5$, $s = 0.05$) and the split size $M = \lceil N_B/L(n)^2 \rceil$ of the
proof ($M = 7$ at $n = 10^6$), the best block-wise policy that accepts or discards each reward on the spot obtains at most $0.882$,
$0.792$, $0.735$, $0.698$, $0.673$ and $0.654$ of $\OPT$ for $n = 10^6, 10^8, \dots, 10^{16}$. With the first block optimized and the
remaining long shots appended, which gives a better lower bound on $\OPT$, the ratios are $0.709$, $0.666$, $0.639$, $0.621$, $0.608$
and $0.598$. In variant R the class also contains the policy that opens the B group without accepting, then the A group, and keeps
the best reward; it is the binding member of the class at every size we computed, and its ratio to $\OPT$ is at least $0.744$,
$0.701$, $0.672$, $0.652$, $0.636$ and $0.624$. All these ratios decrease very slowly, as the logarithms suggest. Tuned parameters
reach $0.578$ for policies that accept on the spot (Proposition~\ref{prop:split}).

\subsection{Further computations}
\label{app:numerics}

\paragraph{Robustness.} Table~\ref{tab:robust} repeats the experiment of Section~\ref{sec:experiments} for identical boxes, for
variant U, and for removal of exactly one or two boxes per round. The worst ratio of $\ALG(t^*)$ in variant U is $1.577$ here and
$1.430$ in Table~\ref{tab:bu}, which uses another set of instances.

\begin{table}[h]
\centering
\begin{tabular}{lccc}
\toprule
Setting & unaware (worst) & $\ALG(t^*)$ (worst) & bound held \\
\midrule
Identical boxes, $1{,}500$ pairs & n/a & $1.377$ & $1{,}500/1{,}500$ \\
Variant U ($q_h = q$), $1{,}500$ pairs & $32.1$ & $1.577$ & n/a \\
Exactly $1$ removal per round, $300$ inst. & $2.52$ & $1.242$ & $300/300$ \\
Exactly $2$ removals per round, $300$ inst. & $6.08$ & $1.308$ & $300/300$ \\
\bottomrule
\end{tabular}
\caption{Robustness. ``Unaware'' is the worse of Weitzman's rule and $\pfix$. ``Bound held'' counts instances where $\ALG(t^*) \ge
(t^* + W^*(t^*))/2$ held, and in the last two rows also $\OPT \le t^* + W^*(t^*)$. Removing exactly $k$ boxes per round is not
covered by Theorem~\ref{thm:main}, whose proof uses independent removal at a common rate.}
\label{tab:robust}
\end{table}

\paragraph{Checks of the correlation inequality and of the step of Brown and Uru.} The conditioning claim of \citet{BrownUru2024}
and the inequality of Remark~\ref{rem:step2} held in $23{,}000$ and $20{,}000$ exact random checks. Inequality \eqref{eq:cov} with
$x^{C_i}$ replaced by a general survival function $s(C_i)$ held in all of $80{,}000$ exact checks, but our proof uses the geometric
form. The exact form $x^c$ matters for Lemma~\ref{lem:cov}: with general weights in place of the factors $1 - x^c$ in the
recursion for the law of $C_k$, the conditional monotonicity of the lemma can fail (we found counterexamples). The identity of
Remark~\ref{rem:dual} was checked at $1{,}500$ random points (difference below $10^{-14}$).

\paragraph{The Lagrangian priority policy.} On the $2{,}400$ pairs of Figure~\ref{fig:ratio} their dual value was at least $\OPT$ in
both variants, and it is tighter than our $t^* + W^*(t^*)$ on $1{,}852$ pairs, as Remark~\ref{rem:dual} explains. Two families,
computed exactly, show that each order can lose a large factor without condition (a). (i) A box worth $H$ with probability
$\varepsilon$ (else $0$) and a box worth $1$, both with cost $\delta$, where $H - \delta/\varepsilon > 1 - \delta$: $\sigma_v$ opens
the long shot first and obtains $-\delta + \varepsilon H + (1 - \varepsilon)(1 - q)(1 - \delta)$, while $\OPT \ge 1 - \delta$; at
$q = 1$ the ratio is at least $(1 - \delta)/(\varepsilon H - \delta)$, which can be close to $1/\varepsilon$. $\ALG(t^*)$ is optimal
on this family. (ii) At $q = 0$, take a box worth $1$ with probability $0.96$ and $K$ long shots with slightly smaller penalties.
There are no ties, and the near-sure box comes first in $\sigma_p$. The policy opens it, usually stops, and obtains at most $0.53$,
$0.37$, $0.24$ and $0.15$ of the optimum for $K = 2, 4, 8, 16$, and the values keep falling with $K$. The value for $K = 4$ is exact;
for the others we compare with $\sigma_v$, which obtains at least $0.975$ of the dual bound. This is consistent with
\citet{BrownUru2024}, who claim nothing in these cases.

\paragraph{Candidates without conditions.} Under a common removal rate the value of a static order with one threshold is a dynamic
program over the position and the number of boxes opened so far, so the following policies are computable in polynomial time. The
first is the better of $\sigma_v$ and $\sigma_p$ (ties in the penalties broken by larger acceptance probability). The second is our
greedy order by $w_i(t)$ with the best single threshold $t$; its family contains $\ALG(t^*)$, so it obtains at least $\OPT/2$ by
Theorem~\ref{thm:main}. Against $V^{\lambda^*}$ both fail, as Proposition~\ref{prop:gap} forces for any policy. Adversarial search over
two-point boxes found the better of the two orders at $0.40\, V^{\lambda^*}$ on twelve boxes, where the best threshold policy obtains
$0.80\, V^{\lambda^*}$, so the better of the two orders is below $0.51\,\OPT$; and the best threshold at $0.62\, V^{\lambda^*}$. An
exhaustive search over all $10!$ static orders at the threshold $v^*$ on the instance of Proposition~\ref{prop:gap} found none above
$0.631\, V^{\lambda^*}$. Against the optimum the best threshold policy did much better: its worst ratio was $0.70$ (variant R) and
$0.83$ (variant U) with up to six boxes, and $0.99$ on the instance of Proposition~\ref{prop:gap}. Against the program of
Lemma~\ref{lem:timelp} its worst ratio was $0.709$ with up to ten boxes, $0.744$ on instances made of two classes of identical boxes
(up to $34$ boxes), and about $0.775$ for identical boxes (up to $80$). The best policy that accepts or discards on the spot reached
at least $0.711$ of the program with up to ten boxes, and there the best threshold policy was within $0.3\%$ of it.
Section~\ref{sec:limits} and Appendix~\ref{app:fillers} explain why these numbers do not extend to large instances.

\paragraph{A stronger program and adaptive orders.} A time-indexed program that also tracks, for each box, the probability that the
search is running while that box is present and unopened forbids reopening a box on the same path; it was valid on all our
instances and within $0.84$ of the optimum on small ones. Its dual prices each step and, for each box, the event that it is still
present and unopened, with box prices that may decay by at most a factor $x(1 - p_j)$ per step; a certificate built only from step
prices fails. An analogue of Lemma~\ref{lem:cov} for orders that change over time is false: for rules that open the first present box
of an order that depends on the step, the product bound of Remark~\ref{rem:step2} fails on an eight-box instance (by $4 \times
10^{-6}$, in exact arithmetic), and for rules that react to which boxes were opened it fails by about $2\%$. Lemma~\ref{lem:cov}
does cover every fixed list, including lists that split groups of identical boxes, so we conjecture that the best fixed list
obtains $1 - 1/e$ of the optimum.

\paragraph{The base model.} We also implemented the general model of \citet{AmanatidisEtAl2025} with time dependent costs and
distributions, processing times and decay, together with their strategy $\pi_{\mathrm{main}}$ using an exact best matching. On
random small instances its value was always at least a quarter of the optimum, as their Corollary~3.10 predicts with an exact
matching, and on the version of removal in which a removed box is discovered only by paying for it, it stayed within $1.61$ of the
optimum.

\end{document}